\documentclass[twocolumn]{article}

\usepackage[T1]{fontenc}
\usepackage{lmodern}%
\usepackage{amsmath,amssymb}
\usepackage[numbers,super,sort&compress]{natbib}
\usepackage{hyperref}
\usepackage{caption}
\usepackage{subcaption}
\usepackage[dvipsnames]{xcolor}
\usepackage{booktabs}
\usepackage{array}
\usepackage{tabularx}
\usepackage[normalem]{ulem}

\usepackage{geometry}
\usepackage{setspace}

\usepackage{graphicx}
\usepackage{float}
\usepackage{dblfloatfix}

\usepackage{multirow}
\newfloat{scheme}{htbp}{los}
\floatname{scheme}{Scheme}
\newfloat{graph}{htbp}{loh}

\usepackage[version = 4]{mhchem}
\usepackage{makecell}
\usepackage{enumitem}
\usepackage{etoolbox}

\providecommand{\botrule}{\bottomrule}
\AtBeginEnvironment{table}{%
  \renewcommand{\footnotetext}[2][]{\par\vspace{2pt}{\footnotesize\ifx\relax#1\relax\else\textsuperscript{#1}\fi#2\par}}}

\graphicspath{{figures/}}

\usepackage{authblk}
\author[1]{Bart\l{}omiej Turowski$^{*,}$}
\author[1]{Zofia Kopacz-Maj}
\author[1,2]{Wojciech Zaleszczyk}
\author[1,2]{Piotr Wojnar}
\author[1]{Tomasz Wojtowicz}
\author[1]{Marcin M. Wysoki\'nski}

\affil[1]{International Research Centre MagTop, Institute of Physics, Polish Academy of Sciences\\ Aleja Lotnik\'ow 32/46, PL-02668 Warsaw, Poland}
\affil[2]{Institute of Physics, Polish Academy of Sciences\\ Aleja Lotnik\'ow 32/46, PL-02668 Warsaw, Poland}

\title{Material and chamber transferability of an unsupervised neural azimuth estimation framework calibrated with a single labeled RHEED video}

\date{*Email: turowski@magtop.ifpan.edu.pl}

\makeatletter
\usepackage{mathptmx}
\usepackage[scaled=0.92]{helvet}
\IfFileExists{microtype.sty}{\usepackage[protrusion=true,expansion=true]{microtype}}{}
\def\tc@paper{a4}
\def\tc@aiv{a4}
\ifx\tc@paper\tc@aiv
\else
\fi
\renewcommand\normalsize{%
   \@setfontsize\normalsize{9bp}{11bp}%
   \abovedisplayskip 7.5\p@ \@plus2\p@ \@minus1\p@
   \abovedisplayshortskip \z@ \@plus3\p@
   \belowdisplayshortskip 3\p@ \@plus3\p@ \@minus3\p@
   \belowdisplayskip \abovedisplayskip
   \let\@listi\@listI}
\renewcommand\footnotesize{%
   \@setfontsize\footnotesize{7}{8}%
   \abovedisplayskip 5\p@ \@plus2\p@ \@minus4\p@
   \abovedisplayshortskip \z@ \@plus\p@
   \belowdisplayshortskip 3\p@ \@plus\p@ \@minus2\p@
   \def\@listi{\leftmargin\leftmargini
               \topsep 3\p@ \@plus\p@ \@minus\p@
               \parsep 2\p@ \@plus\p@ \@minus\p@
               \itemsep \parsep}%
   \belowdisplayskip \abovedisplayskip}
\normalsize
\def\tc@sf{\reset@font\sffamily}
\def\Titlefont{\tc@sf\bfseries\fontsize{18bp}{22bp}\selectfont\raggedright}
\def\Authorfont{\reset@font\rmfamily\fontsize{10.5bp}{13bp}\selectfont\raggedright}
\def\addressfont{\reset@font\rmfamily\fontsize{8bp}{9.75bp}\selectfont\raggedright}
\def\tc@emailfont{\reset@font\rmfamily\fontsize{8bp}{9.75bp}\selectfont\raggedright}
\def\abstractfont{\reset@font\rmfamily\fontsize{9.5bp}{12bp}\selectfont}
\def\keywordfont{\reset@font\rmfamily\fontsize{8bp}{9.75bp}\selectfont\raggedright}
\def\tc@runin#1{{\tc@sf\bfseries #1}\enspace}
\def\tc@rule{\par\nointerlineskip\noindent\rule{\textwidth}{0.4pt}\par\nointerlineskip}

\let\tc@runtitle\@empty
\let\tc@abstract\@empty
\let\tc@keywords\@empty
\def\maketitle{\global\let\tc@runtitle\@title}
\RenewDocumentEnvironment{abstract}{+b}{\gdef\tc@abstract{#1}}{}
\def\tc@titleblock{\newpage\null
  \thispagestyle{plain}%
  \hsize\textwidth\parindent\z@
  \vskip-\topskip\vskip4.96bp
  {\Titlefont\@title\par}%
  \vskip10bp
  {\Authorfont\AB@authlist\par}%
  \vskip5bp
  {\addressfont\AB@affillist\par}%
  \ifx\@date\@empty\else\vskip2bp{\tc@emailfont\@date\par}\fi
  \vskip11bp
  \tc@rule
  \vskip7bp
  {\abstractfont\noindent\tc@runin{Abstract}\ignorespaces\tc@abstract\par}%
  \ifx\tc@keywords\@empty\else\vskip5bp{\keywordfont\noindent\tc@runin{Keywords}\ignorespaces\tc@keywords\par}\fi
  \vskip6bp
  \tc@rule
  \vskip16bp}
\newif\iftc@titledone
\def\tc@emittitle{\global\tc@titledonetrue\twocolumn[\tc@titleblock]}
\def\tc@kwname{Keywords}
\long\def\tc@kwgrab#1\par{\gdef\tc@keywords{#1}\tc@emittitle}
\def\tc@firststar#1{\def\tc@arg{#1}%
  \ifx\tc@arg\tc@kwname\expandafter\@firstoftwo\else\expandafter\@secondoftwo\fi
  {\tc@kwgrab}{\tc@emittitle\tc@section*{#1}}}
\def\tc@firstsection{\@ifstar\tc@firststar{\tc@emittitle\tc@section}}
\def\@seccntformat#1{\csname the#1\endcsname\quad}
\def\sectionfont{\tc@sf\bfseries\fontsize{10bp}{12bp}\selectfont\raggedright}
\def\subsectionfont{\tc@sf\bfseries\fontsize{9bp}{11bp}\selectfont\raggedright}
\def\subsubsectionfont{\tc@sf\bfseries\fontsize{9bp}{11bp}\selectfont}
\def\paragraphfont{\tc@sf\bfseries\fontsize{9bp}{11bp}\selectfont}
\def\tc@section{\@startsection{section}{1}{\z@}{-12bp \@plus -3bp \@minus -2bp}{4bp}{\sectionfont}}
\def\section{\iftc@titledone\expandafter\tc@section\else\expandafter\tc@firstsection\fi}
\renewcommand\subsection{\@startsection{subsection}{2}{\z@}{-9bp \@plus -3bp \@minus -2bp}{2bp}{\subsectionfont}}
\renewcommand\subsubsection{\@startsection{subsubsection}{3}{\z@}{-7bp \@plus -2bp \@minus -1bp}{-0.5em}{\subsubsectionfont}}
\renewcommand\paragraph{\@startsection{paragraph}{4}{\z@}{-7bp \@plus -2bp \@minus -1bp}{-0.5em}{\paragraphfont}}
\DeclareCaptionFont{tc@capfont}{\fontsize{8bp}{9.75bp}\selectfont}
\DeclareCaptionFont{tc@labfont}{\sffamily\bfseries}
\DeclareCaptionLabelSeparator{tc@sep}{.\enspace}
\hypersetup{colorlinks,breaklinks=true,citecolor=blue,linkcolor=blue,urlcolor=blue}
\def\doi{\begingroup\let\do\@makeother\dospecials\catcode`\{=1 \catcode`\}=2 \tc@doi}
\def\tc@doi#1{\endgroup#1}
\renewcommand\bibfont{\reset@font\rmfamily\fontsize{8bp}{9.6bp}\selectfont}
\def\tc@headfont{\tc@sf\fontsize{7.5bp}{9bp}\selectfont}
\def\tc@head{\vbox to\headheight{\vss\hbox to\textwidth{\tc@headfont\strut\tc@runtitle\hfil\thepage}%
  \vskip2.5bp\hrule\@height0.4pt\@width\textwidth}}
\def\ps@headings{%
  \let\@mkboth\@gobbletwo
  \def\@oddhead{\tc@head}\let\@evenhead\@oddhead
  \let\@oddfoot\@empty\let\@evenfoot\@empty}
\def\ps@plain{%
  \let\@mkboth\@gobbletwo
  \let\@oddhead\@empty\let\@evenhead\@empty
  \def\@oddfoot{\hfil\tc@headfont\thepage\hfil}\let\@evenfoot\@oddfoot}
\expandafter\let\expandafter\tc@figstar\csname figure*\endcsname
\expandafter\let\expandafter\tc@endfigstar\csname endfigure*\endcsname
\expandafter\let\expandafter\tc@tabstar\csname table*\endcsname
\expandafter\let\expandafter\tc@endtabstar\csname endtable*\endcsname
\let\figure\tc@figstar \let\endfigure\tc@endfigstar
\let\table\tc@tabstar \let\endtable\tc@endtabstar
\def\tc@tablenotefont{\reset@font\fontsize{8bp}{9.5bp}\selectfont}
\AtBeginEnvironment{table}{\renewcommand\footnotetext[2][]{{\removelastskip\vskip3pt\tc@tablenotefont\hskip0pt%
  \if!#1!\else{\smash{$^{#1}$}}\fi#2\par}}}
\makeatother

\begin{document}
\makeatletter\immediate\write\@auxout{\string\citation{achemso-control}}\makeatother%
\providecommand*{\doi}[1]{\href{https://doi.org/#1}{\nolinkurl{#1}}}%

\maketitle

\begin{abstract}
Locating the crystallographic azimuth of a rotating substrate by reflection high-energy electron diffraction (RHEED) is manual at every mounting. Our earlier data-efficient neural framework achieves sub-degree accuracy for CdTe. Here, we retrain the framework, with the folding period as the only system-specific parameter, separately on 23 growth runs (structures) of (Bi,Sb)$_2$Te$_3$/Si(111) and 15 of ZnSe/GaAs(111)A. The latter were grown in a different molecular beam epitaxy (MBE) chamber from both (Bi,Sb)$_2$Te$_3$ and CdTe. With supervised training, mean errors under leave-one-structure-out evaluation reach $0.42^\circ$ for (Bi,Sb)$_2$Te$_3$/Si(111) and $0.14^\circ$ for ZnSe/GaAs(111)A, demonstrating transferability across materials and MBE chambers. We further show that the framework can be trained unsupervised (label-free), with no operator-identified reference frame in any training video. One frame manually identified in a single video calibrates the azimuth origin after training. The mean error then differs from that of supervised training by at most $0.1^\circ$ for all three materials. Label-free training thus substantially reduces the labeling effort required to adapt the framework to a new material.
\end{abstract}

\section*{Keywords}
molecular beam epitaxy, RHEED, crystallographic orientation, convolutional neural network, transfer across materials, unsupervised training, label-free training

\section{Introduction}\label{sec:intro}

Reflection high-energy electron diffraction (RHEED) is used to monitor surface structure and growth quality during molecular beam epitaxy (MBE) \cite{ChaoShen_2024}. Growers assess the film along a few high-symmetry azimuths. On a rotating substrate these azimuths must be located anew at every mounting, because the holder angle at which a direction appears depends on how the wafer is mounted. Locating them is a manual task, which limits automation, and its angular uncertainty is set by the operator's reading. Our aim is to employ machine learning to reduce this time-consuming manual input of the MBE operator to a minimum.

Machine learning has entered RHEED analysis along two routes. The first classifies static patterns recorded along known directions \cite{Kwoen_2020, Kwoen_2022, Liang_2022}, follows the growth mode at a fixed azimuth \cite{Chong_2024, Kaspar_2025}, or analyzes full video streams statistically \cite{Vasudevan_2014, Provence_2020}. The second reads the stream of the rotating substrate as a whole, to detect a stopped rotation from the total intensity \cite{Anjum_2023}, to monitor the surface state \cite{walieh_2023} or to steer a growth step \cite{Shen_2024, Shen_2026}. Recurrent networks have forecast the RHEED pattern or the growth phase several seconds ahead \cite{Gao_2026, Drera_2026}. In pulsed laser deposition, a deep-learning analysis of the RHEED images of each deposition has guided the choice of the growth parameters for the next one \cite{Liang_2026}. Recently, azimuthal RHEED maps were reconstructed from recorded videos of the rotating substrate, with the wafer angle regressed frame by frame at the few-degree accuracy that the visualization requires \cite{walieh_2025}. A training-free scan, by contrast, locates one symmetric azimuth by stepping the stage through about ten degrees around an approximate setting and scoring the mirror symmetry of each pattern \cite{Haque_2026_acs}. A network trained on in-situ RHEED images of 31 samples \cite{Harris_2025_NL} and regressors trained on about ten expert-labeled samples \cite{Price_2024} have been reported. The labeling effort itself has been addressed for RHEED classification, where a semi-supervised vision transformer with pseudo-labeling graded frames of rotating scandium aluminum nitride (ScAlN) films into six classes from streaky to spotty \cite{Chen_2025}. Contrastive pretraining on unlabeled RHEED videos has served the same purpose \cite{Li_2026_contrastive}. Hundreds of growth runs of one material take a long time to accumulate, so a method must work with the dozens available early and then serve the runs that follow.

We recently introduced a framework that estimates the crystallographic azimuth of a rotating substrate from the video stream of its RHEED pattern with sub-degree accuracy \cite{Turowski_2026}. It combines a neural single-frame azimuth regressor with a physics-aware postprocessing of the predictions accumulated over a known span of rotation. The accuracy is a property of the postprocessing rather than of the network, whose place any azimuth regressor can take. On CdTe buffers grown on GaAs(100) it estimated the azimuth with a mean error of $0.18^\circ$ under leave-one-structure-out (LOSO) evaluation with 20 structures, i.e. independently grown samples (growth runs). Trained on only 7 of them, it still reached a mean error of $0.30^\circ$, although the network alone then erred by $3.65^\circ$ per frame on average.

While the framework is already efficient, its wider adoption requires addressing two challenges. First, its transfer to other materials and growth chambers had not been demonstrated. Second, its training required an operator-identified reference frame in every training video, a reading that takes time and carries its own error.

Here we address both challenges (Figure~\ref{fig:concept}a) by successfully combining unsupervised training of the regressor, termed label-free training, with calibration of its azimuth origin using only a single labeled video. A labeled video provides just one operator-identified reference frame. The training is unsupervised in the sense that no operator-identified reference frame enters it, so the azimuth origin of the trained network is arbitrary. The calibration sets this origin from the labeled video and changes no weight of the network. The main practical gain is a saving of the operator's manual work when the estimator is set up for a new material. Recordings of the rotating substrate accumulate with every growth run, but every reference frame must be found by an operator. In practice, label-free training replaces tens to more than a hundred reference-frame readings per dataset (Table~\ref{tab:datasets}) by just one, while changing the mean error of the azimuth estimation by at most $0.1^\circ$. We test the transfer on two new material systems, one of them grown in a different MBE chamber, and extend the framework beyond the two-fold surface symmetry previously studied for CdTe \cite{Turowski_2026}.

The first system is (Bi,Sb)$_2$Te$_3$ grown on Si(111) in the same growth chamber as in our previous work \cite{Turowski_2026}. It changes the material, the substrate and the surface symmetry, and with it the period from $180^\circ$ to $60^\circ$. The second is ZnSe grown on GaAs(111)A in a growth chamber of another manufacturer, recorded five years earlier by different operators with a different camera. Its three-fold surface symmetry gives a $120^\circ$ period. Across material systems, only the azimuth folding period, set by the surface symmetry (Figure~\ref{fig:concept}b,c), needs to be adjusted. Each new system still requires its own recordings and a retraining, which gives a system-specific model. In supervised training, one reference frame per training video gives the labels of all its frames, because the rotation rate determines the angles between frames.

We report two main sets of results. First, we evaluate the transfer to the two new systems with supervised training under the LOSO protocol, reporting the mean error of the azimuth and the fraction of frames retained. With the partition series of our previous work \cite{Turowski_2026}, we show how the accuracy depends on the number of training structures, and we examine the composition of the error with independent rereadings. Second, we evaluate label-free training of the regressor, whose azimuth origin is calibrated after training with a single labeled video. We compare its mean error with that of supervised training at each number of training structures. Supporting analyses compare input variants and backbones and test the use of weights trained on one system on another.

The article is organized as follows. Section~\ref{sec:experimental} details the data acquisition and the labeling, recalls the framework, introduces label-free training, gives the metrics and the evaluation protocol and lists the minor changes to the framework. Section~\ref{sec:results} first presents the results of supervised training: the transfer, the rotation direction, the dependence on the number of training structures, the composition of the error and the additional analyses. It then presents label-free training with one labeled video and compares it with supervised training. The section closes with the comparison with other approaches and the scope of the results. Section~\ref{sec:conclusions} provides the conclusions. Detailed information and further analyses can be found in the Supporting Information (SI).

\section{Experimental}\label{sec:experimental}

\subsection{Experimental data acquisition}\label{sec:growth}\label{sec:datasets}\label{sec:preprocessing}

To avoid ambiguity, we define two key terms used throughout this work. A \textit{structure} denotes one growth run of one film on one wafer, the statistical unit of this work. A \textit{video} is one recording of the rotating substrate during that growth, with its own reference frame read by the operator.

The (Bi,Sb)$_2$Te$_3$ structures were grown on intrinsic, on-axis Si(111) wafers in the Veeco GENxplor chamber \cite{GENxplor} of our previous work, whose camera and screen-grab utility captured the displayed patterns at 18 frames per second \cite{Turowski_2026}. At 1 revolution per minute (RPM), one rotation spans 1,080 frames, i.e. $0.33^\circ$ per frame. The native oxide of the wafers was removed by etching in hydrofluoric acid, and the wafers were annealed in the growth chamber before growth. The films were grown from compound Bi$_2$Te$_3$ and Sb$_2$Te$_3$ effusion cells and were doped with Cr from a third cell. For 8 structures, additional Te was supplied from an elemental Te cell. The Sb$_2$Te$_3$/Bi$_2$Te$_3$ beam-equivalent-pressure ratio was 0.22--1.39, and the thermocouple reading of the substrate heater during growth was 305--430~$^\circ$C. The band-edge substrate temperature at the growth setpoint, measured with the kSA BandiT system before growth for 17 structures, was 197--320~$^\circ$C. The conditions of every structure are listed in Table~S1.

The ZnSe structures were grown on GaAs(111)A substrates with a $5^\circ$ off-cut toward the $[\bar{1}\bar{1}2]$ direction, in a PREVAC MBE chamber in 2021. The Se/Zn beam-equivalent-pressure ratio was 1.39--4.60, and the thermocouple reading of the substrate heater during growth was 730--850~$^\circ$C. The conditions of every structure are listed in Table~S2. The native oxide of the substrates was removed at a thermocouple reading of 1,100--1,150~$^\circ$C, which corresponds to about 540~$^\circ$C, the thermal oxide-desorption temperature of epi-ready GaAs(111)A \cite{Fuster_2013}. Every fourth frame of the PREVAC chamber's 60-frames-per-second camera was used, about $0.33^\circ$ per frame at 0.83 RPM. One ZnSe structure turned once in 51.7~s (1.16 RPM), and every third frame was used there, $0.35^\circ$ per frame.

The PREVAC recordings show the pattern rotated by $180^\circ$ in the image plane relative to the Veeco recordings of (Bi,Sb)$_2$Te$_3$ and CdTe. Within a system this has no effect. In the evaluations across chambers (SI, Section~S10), the frames of the other chamber were rotated into the network's orientation. For start weights from the other chamber (SI, Section~S11), the frames of the target system were rotated into the orientation of the source network.

The holder obstructions of the Veeco chamber \cite{Turowski_2026}, the blackout and shadow of the holder fingers and, in two tilted structures, the direct beam, were removed by angular windows set per video (SI, Section~S2). This retained 72\% of the recorded (Bi,Sb)$_2$Te$_3$ frames. The finger windows recur every $120^\circ$. After folding to $60^\circ$, the largest gap between the retained angles of a video is $3.0^\circ$ in the median video and at most $5.3^\circ$, whereas the videos pooled cover every folded angle. For ZnSe, the only obstructions are dark passages, which were marked per video and removed.

The preprocessing, the exposure rule and the on-the-fly augmentation are those of our previous work \cite{Turowski_2026}: green channel, crop to the region of interest, bicubic resizing to $96\times56$ pixels and standardization. The region of interest was one box per structure for (Bi,Sb)$_2$Te$_3$ and ZnSe, applied to all its videos (SI, Section~S4).

\subsection{Labels and datasets}\label{sec:labels}

A label is the rotation angle of a frame relative to the reference frame of its video, computed from the frame index and the rotation rate and folded to the folding period $T$. The reference frame is the operator-identified frame showing the chosen direction, a $\langle 1\bar{1}0\rangle$ direction for (Bi,Sb)$_2$Te$_3$, $[1\bar{1}0]$ for ZnSe and $[011]$ for CdTe \cite{Turowski_2026}. The operator read the reference frame of every video on the raw frames of that video. Within a structure of the two new systems, the reference frames of the videos were aligned with each other, and the operator adjusted each on its own video where needed. The reading error is therefore largely common to the videos of a structure (SI, Section~S7).

Table~\ref{tab:datasets} compares the datasets of the three systems. All three datasets contain flat, two-dimensional growth with streaky patterns, and growth quality was not varied. The periods of $60^\circ$ and $120^\circ$ follow from the surface symmetry of the films. Films of Bi$_2$Te$_3$ and (Bi,Sb)$_2$Te$_3$ grown by MBE on Si(111) commonly contain twin domains rotated by $60^\circ$ \cite{Kampmeier_2015, Jalil_2023}, and a film with both domains diffracts with six-fold symmetry \cite{Kriegner_2017, Kim_2016_twin}. The (111) surface of zinc-blende ZnSe, like that of the GaAs substrate, is three-fold \cite{Kim_2016_twin, Kim_2025_ZnSe}. The three-fold symmetry also accommodates a mounting used for 3 of the 15 ZnSe structures (Table~S2). Two pieces cut from one GaAs(111)A wafer were mounted together on the holder, one rotated by $120^\circ$ relative to the other, and the beam crosses from one to the other during a rotation. This rotation equals the folding period, so both pieces share the same folded labels, and the framework handles such a structure like any other. The off-cut of the GaAs(111)A substrates makes the patterns at azimuths $120^\circ$ apart similar but not identical, and the folded labels assign them the same azimuth. On CdTe, the $2^\circ$ off-cut and the tilt of the wafer in its holder likewise make the patterns at azimuths $180^\circ$ apart similar but not identical \cite{Turowski_2026}. The dataset of our previous work \cite{Turowski_2026, Turowski_2026_data} is the reference. It was rerun here with the network, training and postprocessing used for the two new systems (SI, Section~S4).

\begin{table}[!htbp]
\caption{Comparison of the three datasets. Frames are those retained after the removal of obstructed frames. The reading precision of the reference frames was measured per system from repeated blind readings of the same videos, with the protocols detailed in Section~\ref{sec:labels}, and the figures are not pooled. The following units are used: frames per second (fps) and revolutions per minute (RPM).}
\label{tab:datasets}
\footnotesize
\setlength{\tabcolsep}{3pt}
\begin{tabularx}{\textwidth}{@{}>{\raggedright\arraybackslash}p{24mm}*{3}{>{\raggedright\arraybackslash}X}@{}}
\toprule
 & (Bi,Sb)$_2$Te$_3$ & ZnSe & CdTe$^{*}$ \\
\midrule
substrate & Si(111), on-axis & GaAs(111)A, $5^\circ$ off-cut toward~$[\bar{1}\bar{1}2]$ & GaAs(100), $2^\circ$ off-cut toward~$[0\bar{1}\bar{1}]$ \\
\addlinespace[3pt]
growth chamber & Veeco GENxplor & PREVAC & Veeco GENxplor \\
\addlinespace[3pt]
recording era & 2026 & 2021 & 2024--2025 \\
\addlinespace[3pt]
capture path & screen grab, 18 fps, two display programs & camera feed, 60 fps & screen grab, 18 fps \\
\addlinespace[3pt]
rotation rate & 1 RPM & 0.83 RPM\footnotemark[1] & 1 RPM \\
\addlinespace[3pt]
folding period & $60^\circ$ & $120^\circ$ & $180^\circ$ \\
\addlinespace[3pt]
structures / videos / frames & 23 / 59 / 133,321 & 15 / 69 / 135,621 & 20 / 151 / 133,490 \\
\addlinespace[3pt]
precision of one reading, from & four blind readings per video, one principal azimuth at its equivalent positions, $n = 14$ & seven blind readings per video, both principal azimuths at their equivalent positions, $n = 18$ & two readings per video, one turn apart, $n = 14$ \\
\botrule
\end{tabularx}
\footnotetext[*]{Our previous work \cite{Turowski_2026}.}
\footnotetext[1]{One structure: 1.16 RPM.}
\end{table}

The precision of one reading was measured per system from repeated blind readings of the same videos, with different protocols, so the three figures are not pooled (SI, Section~S3). For (Bi,Sb)$_2$Te$_3$, one video of each of 14 structures, drawn at random, was read blind four times, at four symmetry-equivalent azimuths. One reading scatters by $0.31^\circ$. The stored reference of a video scatters about the mean of its four readings by $0.61^\circ$, which corresponds to an error of $0.58^\circ$ for one stored reading after correction for the uncertainty of the mean. For ZnSe, 18 videos were each read blind at seven positions, and one reading scatters by $0.38^\circ$. For CdTe the single-reading repeatability is $0.18^\circ$ \cite{Turowski_2026}. The reading error of a reference frame is common to all labels of its video, so every intercept error reported below contains it. The errors of the three systems are therefore read against references of different precision, and Section~\ref{sec:budget} examines this error in each system. With label-free training, the reading error of the one labeled video enters every estimate. Its reference frame should therefore be read blind several times with a consistency check, as for (Bi,Sb)$_2$Te$_3$.

\subsection{The azimuth estimation framework}\label{sec:recipe}\label{sec:fit}

The high-level methodological approach leveraged in this work builds upon our previous publication \cite{Turowski_2026}. However, beyond demonstrating the transferability of our framework to new materials, one of them grown in a different chamber, we introduce several minor changes and one major advance, label-free training. With label-free training, the framework reduces the manual input from the MBE operator to the identification of a single reference frame in one video. This frame sets the azimuth origin after the training.

Throughout, the \textit{framework} denotes the neural azimuth regressor, its training on the recordings of one material system and the physics-aware postprocessing of its predictions. It was introduced in our previous work \cite{Turowski_2026} with supervised training. The regressor is trained anew for every material system, by supervised or by label-free training. Its architecture and the postprocessing are the same for every material system and for both kinds of training. Only the folding period is set for each material system.

\begin{figure}[htbp]
\centering
\includegraphics[width=\textwidth]{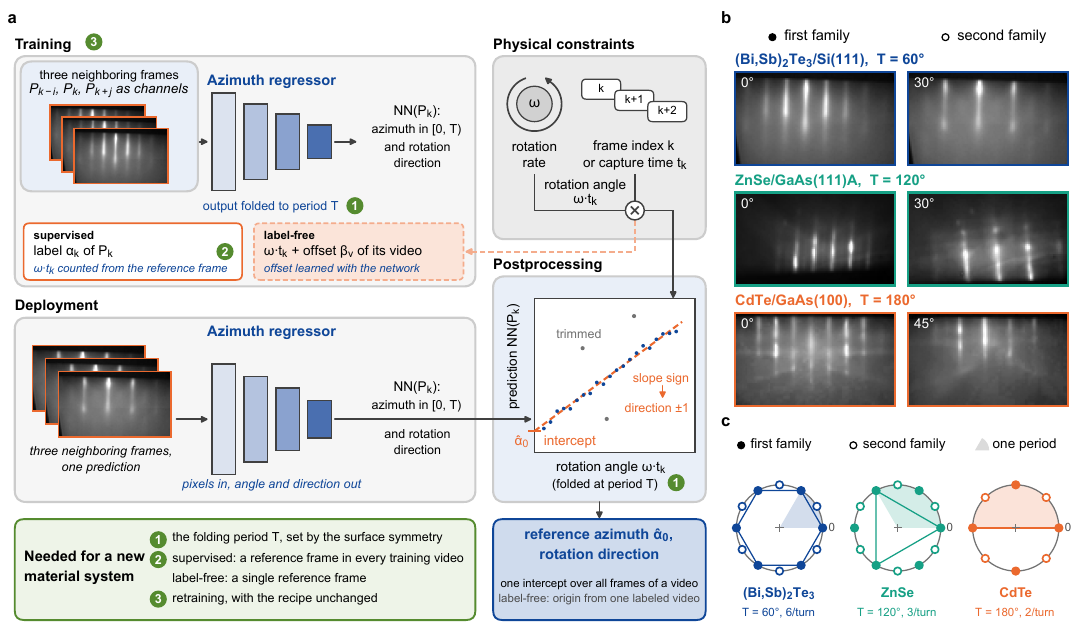}
\caption{\textbf{Division of labor of the estimator and the three systems.} \textbf{(a)} The framework as used in this work. In supervised training, the regressor learns the label $\alpha_k$ of the center frame $P_k$, its rotation angle $\omega t_k$ from the reference frame, folded to the period $T$. In label-free training, an offset $\beta_v$ per video, learned with the network, replaces the reference frame, and one labeled video fixes the azimuth origin afterwards (Figure~\ref{fig:lfconcept}). In deployment, the network returns the folded azimuth and the rotation direction. The postprocessing assumes the known rotation kinematics, trims deviating frames and returns one intercept per video, the estimated reference azimuth $\hat\alpha_0$. The slope sign gives the direction independently of the network. \textbf{(b)} Network input ($96\times56$ pixels) at the two principal azimuth families, $\langle 1\bar{1}0\rangle$ and $\langle 11\bar{2}\rangle$ on (111), $\langle 110\rangle$ and $\langle 100\rangle$ on (100), each frame on its own linear gray scale. \textbf{(c)} Folding periods, with the markers of (b), one period shaded and lines joining the azimuths that the folded label treats as one.}\label{fig:concept}
\end{figure}

Figure~\ref{fig:concept}a shows the steps of the framework as used in this work, for supervised and for label-free training. Several structures of a particular material, on the order of 10--20, are grown and their RHEED videos collected. In our previous work \cite{Turowski_2026} this material was CdTe. A neural network is then trained to predict the azimuth of every frame (cf. panel Training in Figure~\ref{fig:concept}a). In \textit{supervised training}, the operator identifies one reference frame in every training video, and the rotation rate gives the label of every other frame, as described in Section~\ref{sec:labels} (solid-outline box in Figure~\ref{fig:concept}a). In \textit{label-free training}, introduced in Section~\ref{sec:lfmethods}, the target of a frame is instead its rotation angle plus an offset of its video, learned with the network (dashed-outline box in Figure~\ref{fig:concept}a). Finally, the postprocessing combines the scattered predictions of the deployed regressor into one azimuth (cf. panels Deployment and Postprocessing in Figure~\ref{fig:concept}a).

To extract one azimuth per video and the rotation direction, the postprocessing leverages the known constant rotation rate. Under ideal conditions, the network's predictions follow a linear trajectory with a slope of $\pm1$ when plotted against the rotation angle of each frame, known from the frame index. Both are folded to the period $T$. For the prediction $NN(P_k)$ of frame $P_k$ at the rotation angle $\omega t_k$, this trajectory is $NN(P_k) = (\hat\alpha_0 + s\,\omega t_k) \bmod T$, with $s = \pm1$. Within this formulation, the sign of the slope determines the rotation direction, whereas the intercept is the azimuth at rotation angle zero. This is the azimuth of the reference frame, from which the angles are counted. To ensure robustness against outliers, the postprocessing evaluates the residuals relative to this ideal line and removes deviating frames in a trimming procedure. It does so for both signs of the slope and keeps the sign that retains more frames. The final intercept is then obtained by computing the circular mean of the retained residuals. The postprocessing is that of our previous work \cite{Turowski_2026}, with $T$ in place of $180^\circ$ and with three changes. The trimming thresholds are scaled with the period, one intercept is obtained per video and the rotation direction is decided on the whole video (SI, Section~S4, points (iv) to (vi)).

The network and the training recipe are those of our previous work \cite{Turowski_2026}, with the output period set to the folding period $T$. The backbone, ResNet-50 or ResNet-18 \cite{He_2016}, starts from ImageNet weights and is trained with AdamW \cite{loshchilov2019} with the hyperparameters of the previous work (Table~S13). Supervised and label-free training use the same network, loss, number of epochs and batch size. Applying the framework to a new material system therefore requires the folding period of its surface symmetry, a retraining on its own recordings and reference frames (green box of Figure~\ref{fig:concept}a). Supervised training needs a reference frame in every training video, and label-free training a single one.

\subsection{Label-free training}\label{sec:lfmethods}

\begin{figure}[htbp]
\centering
\includegraphics[width=\textwidth]{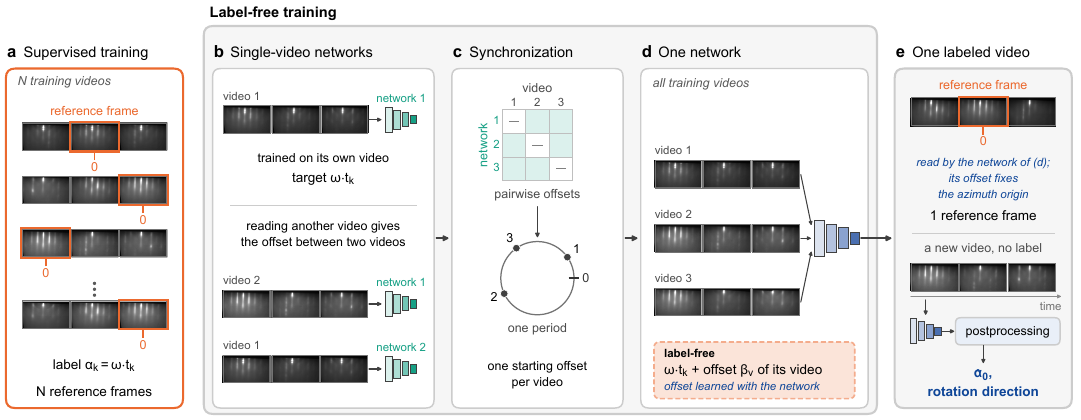}
\caption{\textbf{Supervised and label-free training.} \textbf{(a)} Supervised training. The operator identifies one reference frame in every training video, and the label $\alpha_k$ of each frame is its rotation angle $\omega t_k$ counted from the reference frame of its video. \textbf{(b)--(d)} Label-free training. \textbf{(b)} One single-video network per training video is trained on that video alone, with the rotation angle $\omega t_k$ from an arbitrary zero as its target. Each network reads the other videos, and each reading gives a pairwise offset. \textbf{(c)} An angular synchronization of the pairwise offsets, in which each structure counts once, gives one starting offset per video on a common, arbitrary azimuth origin (0 on the circle, which spans one period). \textbf{(d)} One network is trained on all training videos with the targets $\omega t_k + \beta_v$. The offsets $\beta_v$ start at the values of (c), are held fixed in the first epoch and are then learned with the network. \textbf{(e)} One labeled video. The operator identifies its reference frame, the network of (d) reads the video, and the offset of that video fixes the azimuth origin. A new video is then read with no label, and the postprocessing returns its reference azimuth $\hat\alpha_0$ and the rotation direction. No recording of a holdout structure enters (b) to (d).}\label{fig:lfconcept}
\end{figure}

In this subsection we introduce label-free training of the regressor, whose azimuth origin is calibrated only after training, with one reference frame in total, identified in a single video (Figure~\ref{fig:lfconcept}). No reference frame enters the training, neither in its targets nor in the selection of the checkpoint. In each video the rotation angle $\omega t_k$ is counted from a zero drawn at random, uniformly over the period, from a recorded seed (Table~S13). Only the rotation angle between the frames of a video therefore remains as information. The target of a training frame is $\omega t_k + \beta_v$, folded to the period, where the \textit{offset} $\beta_v$ is one number per video. The structures are divided in the same way as for supervised training. The network is trained on the training structures, two of which serve as validation structures for the selection of the checkpoint, and the remaining holdout structures serve only to score it. A division with one holdout structure is a \textit{fold}, and one with several is a \textit{partition}. Section~\ref{sec:evaluation} uses both terms for the evaluation protocol and for the comparison of supervised and label-free training.

Label-free training has three steps, and the calibration follows as the fourth (Figure~\ref{fig:lfconcept}b--e). First, one \textit{single-video network} is trained for every training video on that video alone, with the rotation angle from the random zero as its target (Figure~\ref{fig:lfconcept}b). Each single-video network then reads the other videos of the training and validation structures, without augmentation. The postprocessing of its predictions on such a video gives an intercept, the azimuth that the network assigns to rotation angle zero of that video. The network counts azimuths from the random zero of its own video. The intercept is therefore the angle between the random zeros of the two videos, as this network reads it, and we call it their \textit{pairwise offset}.

Second, the pairwise offsets of a fold or partition are combined into one starting offset per video (Figure~\ref{fig:lfconcept}c) by angular synchronization \cite{Singer_2011}. This method treats every pairwise offset as an angle on the circle of the period. Its eigenvector form, used here, gives the offsets of all videos from all pairwise offsets at once. The result is one starting offset per training and validation video, defined up to one common constant, which is set at random from a recorded seed.

Third, one network is trained on all training videos with the targets $\omega t_k + \beta_v$, starting from these offsets (Figure~\ref{fig:lfconcept}d). The offsets of the training videos are trainable parameters, kept beside the weights of the network. They are held fixed during the first epoch and are then updated with the weights by the same loss. After training, $\beta_v$ is the azimuth that the network assigns to rotation angle zero of that video. The images tie the videos together, because frames that look alike must receive the same azimuth whichever video they come from. All videos therefore share one \textit{azimuth origin}, the azimuth that the network calls zero, and this origin is arbitrary. The checkpoint is selected on the validation videos, which have no reference frame either, by how closely the predictions follow the rotation within each video.

Fourth, the azimuth origin is calibrated with one labeled video (Figure~\ref{fig:lfconcept}e). A reference frame enters here for the first time. The postprocessing is applied to the network's predictions on this video, with the rotation angle counted from its reference frame. Its intercept is then the azimuth that the network assigns to the reference frame, i.e. the offset of the labeled video. It is subtracted from the intercept of every video read afterwards, which sets the azimuth origin, and no weight of the network changes.

No recording of a holdout structure entered the first three steps, and in every fold and partition the starting offsets were computed from the readings among its own videos only. The network and the postprocessing are those of supervised training. In deployment, one single-video network is trained once for every video of the training set. The training settings of the single-video networks, the rules for discarding a reading, the weights of the synchronization and the selection criterion are given in the SI (Section~S12).

\subsection{Metrics, accuracy levels and evaluation protocol}\label{sec:metrics}\label{sec:evaluation}\label{sec:statistics}

To evaluate performance, we define metrics for the framework as a whole and for the network alone. The labels of a video count the azimuth from its reference frame, so an exact estimate has an intercept of zero. The \textit{intercept} $\hat\alpha_0$ that the postprocessing assigns to a video (cf. Figure~\ref{fig:concept}a, panel Postprocessing) therefore directly represents the signed error of the estimated reference azimuth. Its absolute value serves as our primary accuracy metric, the \textit{intercept error}. To report overall performance, these errors are averaged hierarchically. Their mean over the videos of a structure is the \textit{per-structure error}, and its mean over all structures is the \textit{mean intercept error} (denoted as mean $|$intercept$|$ in tables and figures).

To contextualize this accuracy, we compare it, following the approach in our previous work \cite{Turowski_2026}, with the \textit{bare MAE}, the mean absolute error (MAE) of the network's per-frame predictions prior to postprocessing. While the bare MAE averages the errors of single frames, the intercept error is the error of the one azimuth that the postprocessing returns for a video. The \textit{survival}, the fraction of frames that the postprocessing retains, is reported with the intercept errors. It shows how many of the network's predictions follow the known rotation, so a low error is meaningful only if most frames are retained. The bare MAE and the intercept error are taken over the frames of a video.

The two accuracy levels are those of our previous work \cite{Turowski_2026}. The \textit{target error level} ($\pm0.5^\circ$) is the precision with which an experienced grower locates the principal azimuths by eye. The \textit{error tolerance level} ($\pm1^\circ$) is the largest error that still leaves only a small manual correction. Section~\ref{sec:labels} gives the precision with which the reference frames of this work were read.

As in our previous work \cite{Turowski_2026}, each LOSO fold holds out one structure and validates on two. Each structure serves as a validation structure in exactly two LOSO folds (SI, Section~S4). Furthermore, the partition series of the previous work trains on $p$ structures, two of them for validation, and holds out the rest. Here $p = 7$, 10, 12, 15, 17 and 20 for (Bi,Sb)$_2$Te$_3$, 7, 10 and 12 for ZnSe and 7, 10, 12, 15 and 17 for the CdTe rerun. Every series ends at LOSO. For every $p$, ten partitions were drawn at random before training, each with a distinct holdout set and a random validation pair, from a recorded seed (Table~S13).

The structure is the statistical unit, because its videos share the growth run and the mounting. Intervals are two-sided 95\% percentile bootstrap intervals with 10,000 resamples of structures with replacement. The survival is pooled over frames, except where it is given per structure. A structure lies within an error level if its per-structure error does not exceed that level. Paired differences are taken per structure, between the two results for the same fold or partition, and are then averaged over structures. In the partition series, a structure that is held out in several partitions is counted once, with the mean of its errors.

Every network was trained once, with one fixed seed, except one supervised ZnSe fold retrained for the selection check described at the end of this subsection, so the intervals contain the variation between structures, not between repeated trainings. Partitions and validation pairs were drawn with recorded seeds before any training (Table~S13). The results rest on 1,260 trainings (Table~S14). The computers, the software and the training times are listed in the SI (Section~S13, Table~S14).

After label-free training, the intercepts of the holdout videos, with the offset of the labeled video subtracted, were scored against their stored reference frames, the only use of the holdout labels. Any video of the training and validation structures can serve as the labeled video, so each holdout structure was scored for every such choice. Its error with one labeled video is the median over the choices, i.e. the error for \textit{a typical labeled video}. The calibration was also scored with \textit{three labeled videos}, each the first recorded video of a different structure, whose three offsets give one circular median that is subtracted. The error is then the median over all three-structure combinations. In a partition each holdout structure was scored in this way.

Label-free training used the folds and partitions of supervised training, with the same validation structures, seed, evaluation order and trimming thresholds. In supervised training, the checkpoint was selected on a validation MAE not wrapped at the period, in label-free training on the wrapped one. One supervised ZnSe fold retrained with the criterion of label-free training shifted its intercepts by $0.03^\circ$. One fold does not bound this term for a mean over structures. It may be larger on (Bi,Sb)$_2$Te$_3$, whose period is the shortest, and the paired differences reported in Sections~\ref{sec:labelfree} and~\ref{sec:lfladder} contain it. The paired differences between label-free and supervised training are formed per holdout structure on identical folds or partitions and resampled over structures.

\subsection{Minor changes to the framework}\label{sec:training}

The framework as used here contains seven minor changes to its form in our previous work \cite{Turowski_2026}. They apply to both supervised and label-free training. None was tuned per system, and the measured effects on the mean intercept error are at most about $0.04^\circ$. These effects are reported in Section~\ref{sec:additional} and in the SI (Sections~S4 and S8). Six of them concern the procedure: (i) one region of interest per structure, (ii) standardization over all retained frames of a dataset, (iii) validation structures from one random order shared by all folds, (iv) trimming thresholds scaled with the period, (v) one intercept per video and (vi) the rotation direction decided on the whole video. They are described in the SI (Section~S4). The seventh is that the network reads three neighboring frames of a video in place of one.

The six changes of procedure were applied in a rerun on the CdTe dataset, with a ResNet-50 that reads a single frame and has no direction output, as in our previous work \cite{Turowski_2026}. Four of them change the procedure there (SI, Section~S4). Supervised training then gives a mean intercept error of $0.18^\circ$ with 98.6\% of frames retained (Table~S6). Paired over the 20 structures, it differs from the published result by less than $0.01^\circ$, and the interval of this difference includes zero (SI, Section~S4).

For the seventh change, three input variants were trained. The \textit{raw} variant has the input of the single-frame network of our previous work \cite{Turowski_2026}, one standardized frame replicated to the three channels, and no direction output. The rerun on the CdTe dataset used this variant. The \textit{frame-wise} variant reads one frame standardized per frame, to zero mean and unit variance. The \textit{temporal} variant reads three such frames of one video, $P_{k-i}$, $P_k$ and $P_{k+j}$, in its three channels (Figure~\ref{fig:concept}a). Like the 3D ResNet of the previous work, which read four consecutive frames, it gives the network neighboring frames of the rotation, here in the input channels of the 2D network \cite{Karpathy_2014, walieh_2025}. An additional output, the \textit{direction output}, learns the direction from the first to the third channel. At evaluation, at a stride of one frame, the channels hold the preceding frame first (forward), the swapped order (reverse, i.e. the video played backwards, with the opposite correct direction) or one frame (single frame). A video's direction is the sign of its mean direction output, undecided below 0.5 in magnitude.

We selected the temporal variant, which adds the direction output at about 2--3\% longer training and a short frame buffer at inference. The temporal variant with ResNet-50, evaluated in the forward order, is the \textit{selected combination}, and all results are for it unless stated otherwise. The selected combination was chosen on the holdout structures on which it is reported, so its errors may be optimistic, by no more than the spread between the six combinations (Table~S6). The sampling of the three frames in training and the comparison of the six combinations are given in the SI (Section~S8, Table~S13).

\subsection{Use of a large language model}\label{sec:llm}

A large language model (Claude Fable 5.2 and Claude Opus 5.5, Anthropic) was used under the authors' supervision. It assisted with code implementation, literature search and the suggestion of analytical approaches for tasks set by the authors. It also assisted with language drafting and refinement across the manuscript and the Supporting Information, based on the authors' outlines and data. All analyses, numerical outputs and text were thoroughly verified, edited and approved by the authors, who take full responsibility for the content of this work.

\section{Results and Discussion}\label{sec:results}

Sections~\ref{sec:transfer} to~\ref{sec:additional} give the results of supervised training. Sections~\ref{sec:labelfree} to~\ref{sec:lfsummary} give those of label-free training and compare the two trainings on the same folds and partitions. Section~\ref{sec:prior} compares the framework with other approaches to azimuth estimation, and Section~\ref{sec:scope} states the scope of the results.

\subsection{Transfer to \texorpdfstring{(Bi,Sb)$_2$Te$_3$}{(Bi,Sb)2Te3}/Si(111) and ZnSe/GaAs(111)A with supervised training}\label{sec:transfer}

Retrained by supervised training, with the folding period as the only parameter that differs between systems, the estimator transfers to both new systems (Table~\ref{tab:headline}). Under LOSO evaluation the mean intercept error is $0.42^\circ$ [0.28, 0.58] over 23 (Bi,Sb)$_2$Te$_3$ structures and $0.14^\circ$ [0.07, 0.22] over 15 ZnSe structures. The CdTe rerun gives $0.17^\circ$ [0.15, 0.20], in line with the $0.18^\circ$ of our previous work \cite{Turowski_2026}. The postprocessing retains 96.2, 99.2 and 99.1\% of the frames of the three systems, in this order (Table~\ref{tab:headline}). Brackets give 95\% bootstrap intervals over structures. The bare MAE of the network is $0.72^\circ$ on (Bi,Sb)$_2$Te$_3$, $0.56^\circ$ on ZnSe and $0.74^\circ$ on the CdTe rerun. In Figure~S1 of the SI, we show the scatter of the bare predictions that the postprocessing reduces to one intercept, for one near-median holdout video per new system.

\begin{table}[htbp]
\caption{Leave-one-structure-out error of the network, postprocessed. Quantities as defined in Section~\ref{sec:metrics}. Brackets give 95\% bootstrap intervals over structures. The last three columns give standard deviations of the network's signed intercepts between turns, videos and structures (Table~S4). The CdTe videos are single rotations, hence no turn-to-turn term (--). Their reference frames were not aligned with each other, so the video-to-video term contains the reading error of each video, $0.18^\circ$.}
\label{tab:headline}
\footnotesize
\setlength{\tabcolsep}{3pt}
\begin{tabular}{@{}c@{}}\setbox0=\hbox{%
\begin{tabular*}{\textwidth}{@{\extracolsep{\fill}}llllllll@{}}
\toprule
\multicolumn{5}{l}{} & \multicolumn{3}{c}{standard deviation} \\
\cmidrule(l){6-8}
System & bare MAE & \shortstack[l]{\strut mean $|$intercept$|$\\{}\strut [95\% CI]} & survival & \shortstack[l]{\strut within\\{}\strut $0.5^\circ$ / $1^\circ$} & \shortstack[l]{\strut turn to\\{}\strut turn} & \shortstack[l]{\strut video to\\{}\strut video} & \shortstack[l]{\strut structure to\\{}\strut structure} \\
\midrule
(Bi,Sb)$_2$Te$_3$ & $0.72^\circ$ & $0.42^\circ$ [0.28, 0.58] & 96.2\% & 15/20 of 23 & $0.07^\circ$ & $0.18^\circ$ & $0.51^\circ$ \\
ZnSe & $0.56^\circ$ & $0.14^\circ$ [0.07, 0.22] & 99.2\% & 15/15 of 15 & $0.06^\circ$ & $0.06^\circ$ & $0.19^\circ$ \\
CdTe (rerun) & $0.74^\circ$ & $0.17^\circ$ [0.15, 0.20] & 99.1\% & 20/20 of 20 & -- & $0.17^\circ$ & $0.14^\circ$ \\
\botrule
\end{tabular*}}%
\ifdim\wd0>\textwidth\resizebox{\textwidth}{!}{\box0}\else\box0\fi\end{tabular}
\end{table}

\begin{figure}[htbp]
\centering
\includegraphics[width=\textwidth]{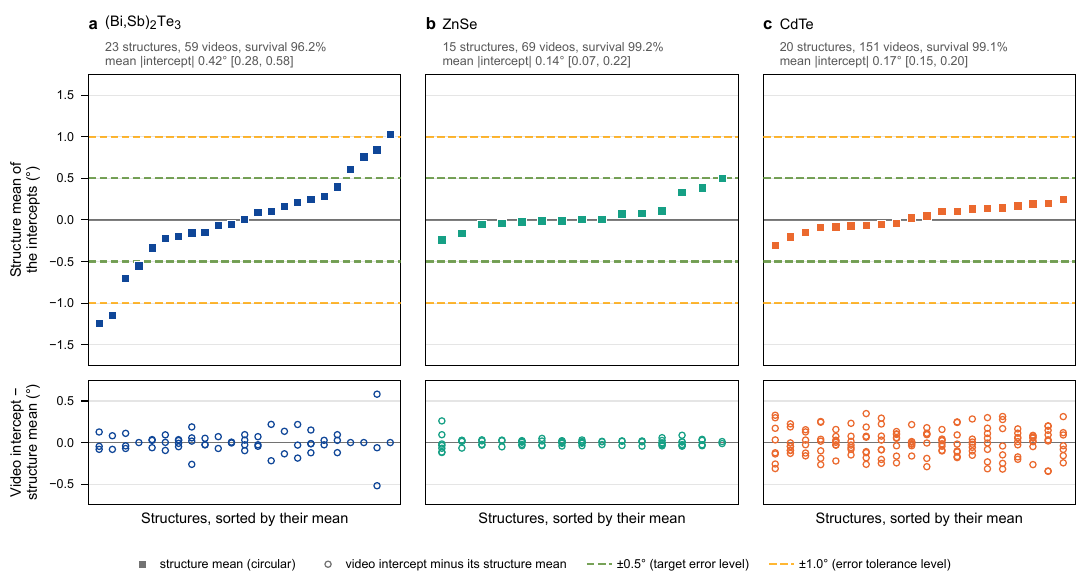}
\caption{\textbf{Per-structure intercepts of the three systems under leave-one-structure-out evaluation.} \textbf{(a)} (Bi,Sb)$_2$Te$_3$, folding period $60^\circ$, \textbf{(b)} ZnSe, $120^\circ$, \textbf{(c)} CdTe, $180^\circ$. Each column is one holdout structure, and the columns are sorted by the structure mean. The upper row shows the circular mean of the signed intercepts $\hat\alpha_0$ of each structure's videos. This mean is the shift that the videos of a structure have in common, named the per-structure constant. The lower row shows each video's intercept minus the mean of its structure. Both rows have the same scale, so the spread of the means between structures compares directly with that of the videos within a structure, as discussed in Section~\ref{sec:budget}. Green and light orange dashed lines mark the target error level ($\pm0.5^\circ$) and the error tolerance level ($\pm1.0^\circ$), and the gray lines zero. Three (Bi,Sb)$_2$Te$_3$ structures lie beyond the error tolerance level. CdTe is the dataset of our previous work \cite{Turowski_2026} rerun under this work's procedure, not that work's result. Section~\ref{sec:labels} gives the different reading protocols of the three references.}\label{fig:intercepts}
\end{figure}

Every structure of the three systems lies within the error tolerance level ($\pm1^\circ$) except three of (Bi,Sb)$_2$Te$_3$ (cf. Figure~\ref{fig:intercepts} and Table~\ref{tab:headline}). Within the target error level ($\pm0.5^\circ$) lie 15 of the 23 (Bi,Sb)$_2$Te$_3$ structures, all 15 ZnSe structures and all 20 structures of the CdTe rerun. Among them are the three ZnSe structures grown on two wafer pieces, with per-structure errors of 0.08--$0.50^\circ$ (Table~S2). The mean intercept error is higher on (Bi,Sb)$_2$Te$_3$ than on ZnSe and CdTe. The three are scored against reference frames read with different precision, quantified as described in Section~\ref{sec:labels}, so the differences between them do not measure the estimator alone.

To summarize, the framework introduced in our previous work \cite{Turowski_2026} transfers to the two material systems tested, with the folding period as the only system-specific parameter. The two new systems depart from the previous work to different degrees. (Bi,Sb)$_2$Te$_3$ changes the material, the substrate and the surface symmetry, whereas the chamber, the camera and the capture path, a screen grab at 18 frames per second, are those of the previous work. ZnSe in addition changes the chamber and its manufacturer, the camera and the capture path, and was recorded five years earlier by other operators (the differences are outlined in Table~\ref{tab:datasets}). Its frames were taken from the camera feed at 60 frames per second, not from a screen grab. Each system changes more than one factor at once, so the effect of a single factor, such as the chamber, is not isolated.

\subsection{Rotation direction and estimates before a full turn}\label{sec:direction}

Beyond the reference azimuth, the network gives the rotation direction. For each video, its direction output is correct, wrong or undecided. A video is undecided if its mean direction output stays below 0.5 in magnitude. All videos of the datasets turn in one direction, so the opposite direction was tested with the frames played backwards. The output was never wrong in any of the three systems, in either playback direction (SI, Section~S5).

An estimate is also available before the first turn is complete. Over the videos with a full first turn, the intercept from the first $180^\circ$ is compared with that of the whole turn. In 95\% of them the two differ by at most $0.25^\circ$ on (Bi,Sb)$_2$Te$_3$, $0.22^\circ$ on ZnSe and $0.11^\circ$ on the CdTe rerun (SI, Section~S5). Both intercepts share the reference frame, so the difference carries no reading error.

\subsection{Accuracy vs. the number of training structures}\label{sec:ladder}

\begin{figure}[t]
\centering
\includegraphics[width=\textwidth]{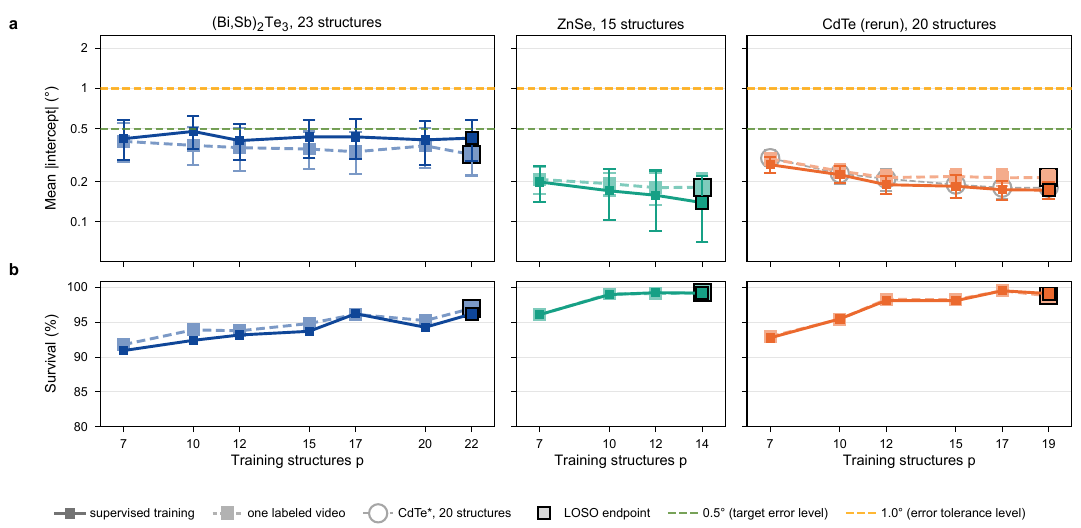}
\caption{\textbf{Every video labeled and one labeled video against the number of training structures $p$.} Each system has its own column. \textbf{(a)} Mean $|$intercept$|$ on a logarithmic axis, after supervised training (system color, solid lines) and for a typical labeled video after label-free training (lighter shade, dashed lines, larger squares drawn beneath). \textbf{(b)} Survival after supervised and label-free training, pooled over the frames of all holdout videos at each $p$. Values in (a) are means over the distinct holdout structures, with 95\% bootstrap intervals over structures. The points with a black edge are the leave-one-structure-out (LOSO) endpoints of the partition series. In the CdTe column of (a), the light gray dashed curve with open circles, labeled CdTe* in the legend, is the result published in our previous work \cite{Turowski_2026}. Green and light orange dashed lines mark the target error level ($0.5^\circ$) and the error tolerance level ($1.0^\circ$). Lines connect the points only as a guide for the eye.}\label{fig:ladder}
\end{figure}

The dependence of the error on the number of training structures was measured with the partition series of our previous work \cite{Turowski_2026}. In this series the network is trained on $p$ structures, two of them for validation, and evaluated on the remaining structures, in ten random partitions for every $p$. On ZnSe and the CdTe rerun the error rises as training structures are removed (Figure~\ref{fig:ladder}a, Table~S3). From LOSO evaluation to 7 training structures the mean intercept error rises from $0.14^\circ$ to $0.20^\circ$ on ZnSe and from $0.17^\circ$ to $0.27^\circ$ on the CdTe rerun. The fraction of frames retained falls from 99.2 to 96.1\% and from 99.1 to 92.8\% (Figure~\ref{fig:ladder}b). The previous work reported $0.18^\circ$ and $0.30^\circ$ at the same two points \cite{Turowski_2026}. On (Bi,Sb)$_2$Te$_3$ the fraction of frames retained also falls, from 96.2 to 90.9\%, whereas the mean intercept error shows no rise. It is $0.42^\circ$ with 7 training structures and $0.42^\circ$ under LOSO evaluation, and between $0.41^\circ$ and $0.48^\circ$ for the values of $p$ in between. With 7 training structures, the mean intercept error thus lies below the target error level in all three systems, as the previous work showed for CdTe.

\subsection{Composition of the error}\label{sec:budget}

Section~\ref{sec:transfer} showed a higher mean intercept error on (Bi,Sb)$_2$Te$_3$ than on ZnSe and the CdTe rerun. To understand this difference, we examine how the intercepts scatter within and between structures. In both new systems, (Bi,Sb)$_2$Te$_3$ and ZnSe, the intercepts of a structure's videos lie close to their mean (lower row of Figure~\ref{fig:intercepts}a,b). This common value is shifted from zero by a different amount in each structure (upper row). We call this shift, which the videos of a structure have in common, the \textit{per-structure constant}. It carries a sign, unlike the per-structure error of Section~\ref{sec:evaluation}, which averages the absolute values. How much of the error it carries follows from the spread of the intercepts at three levels (standard deviations, Table~S4). The intercepts of the single turns of one video scatter by $0.07^\circ$ on (Bi,Sb)$_2$Te$_3$ and $0.06^\circ$ on ZnSe. The intercepts of the videos of one structure scatter about their mean by $0.18^\circ$ and $0.06^\circ$. The constants scatter between structures by $0.51^\circ$ and $0.19^\circ$. The per-structure constant thus carries most of the error in both new systems. The reference frames of the CdTe videos were not aligned with each other. On the CdTe rerun the spread between structures is $0.14^\circ$, and that within a structure, $0.17^\circ$, is the size of the reading error of one video, $0.18^\circ$ \cite{Turowski_2026}.

The per-structure constant can have the following two origins. The first is the operator's reading of the reference frames. Within a structure of the two new systems, the reference frames were aligned with each other. A deviation from the true direction is therefore largely common to the videos of a structure. The second is the network, which can assign a shifted azimuth to all videos of a structure. This is the estimator's own error. A physical effect of the mounting or the crop may also contribute and cannot be separated from the two. Measured against the stored reading alone, the two origins cannot be told apart, because the intercept is the difference between the network's azimuth and that reading. An independent reference is therefore needed. For (Bi,Sb)$_2$Te$_3$ it is the mean of the four blind readings described in Section~\ref{sec:labels}, made for one video of each of 14 structures. For ZnSe it is the mean of blind rereadings by the same operator, and for the CdTe rerun the mean of a second reader's readings. Both the network's intercepts and the stored readings are measured against this independent reference (SI, Section~S7).

In all three systems, the data leave open which of the two contributes more. On the reread videos, the network's intercepts scatter about the independent reference by $0.60^\circ$ on (Bi,Sb)$_2$Te$_3$, $0.29^\circ$ on ZnSe and $0.22^\circ$ on the CdTe rerun. The stored readings scatter about it by $0.61^\circ$, $0.34^\circ$ and $0.17^\circ$ (Table~S5). The ratios of the two spreads are 0.99 [0.58, 1.81], 0.85 [0.58, 1.36] and 1.27 [0.80, 1.85], and every interval includes 1 (95\% intervals over videos). With each structure treated as one unit, the intervals of ZnSe and the CdTe rerun include 1 as well (Table~S5). The network thus lies about as close to the independent reference as the operator's stored readings do. On ZnSe and the CdTe rerun, the uncertainty of the independent reference itself is more than half as large as either spread (SI, Section~S7).

The lower accuracy on (Bi,Sb)$_2$Te$_3$ is therefore governed by the per-structure constant. Neither the postprocessing nor the size of the training set, which the partition series of Section~\ref{sec:ladder} varies (cf. Figure~\ref{fig:ladder}a), is the limiting factor. The network's intercepts and the stored readings show a comparable spread about the independent reference, and a physical effect of the mounting or the crop may also enter. The present data therefore do not isolate a single dominant source of the per-structure constant.

\subsection{Additional analyses of supervised training}\label{sec:additional}

As in our previous work \cite{Turowski_2026}, we examined the contribution of each ingredient of the estimator, with supervised training. Among the six combinations of input variant and backbone introduced in Section~\ref{sec:training}, the mean intercept error differs by at most about $0.04^\circ$ in the paired comparisons of all three systems. The per-structure survival differs by at most 0.9 percentage points (Table~S6). As reported for CdTe in the previous work, the network reads the central part of the pattern (Table~S7). The trained weights of one system do not give a usable estimate on the other without retraining (Table~S8). Applied to the other system's frames, the (Bi,Sb)$_2$Te$_3$ networks retain 25.5\% of the ZnSe frames and the ZnSe networks 33.6\% of the (Bi,Sb)$_2$Te$_3$ frames. Scored in the same way, at the $60^\circ$ period common to both systems, they retain 96.2 and 98.5\% of the frames of their own systems. Started from the weights of another system instead of ImageNet, the retraining at $p = 7$ and 10 changes the mean intercept error by at most $0.05^\circ$ and never lowers the pooled survival (Table~S9). Overall, the framework transfers between systems, whereas the weights carry only a small benefit for the regressor.

\subsection{Label-free training with one labeled video}\label{sec:labelfree}

In order to minimize the manual effort needed to apply our framework to a new material, we extend it such that only a single labeled video is needed to read the azimuth. Label-free training, described step by step in Section~\ref{sec:lfmethods} (Figure~\ref{fig:lfconcept}), was run on the folds and partitions of supervised training, so the two are compared on the same holdout structures. The errors are given for a typical labeled video and, in Section~\ref{sec:lfladder}, for three labeled videos, both defined in Section~\ref{sec:evaluation}. The calibration changes no weight, so the labeled video need not be a training video. Here every video of the training and validation structures served in this role, and the weights were never trained on those of the validation structures. The offset of a video is the azimuth that the network assigns to rotation angle zero of that video. In a training video this zero is drawn at random, so the offset is a coordinate and may take any value. It is not an error, unlike the per-structure constant of Section~\ref{sec:budget}.

\begin{figure}[t]
\centering
\includegraphics[width=\textwidth]{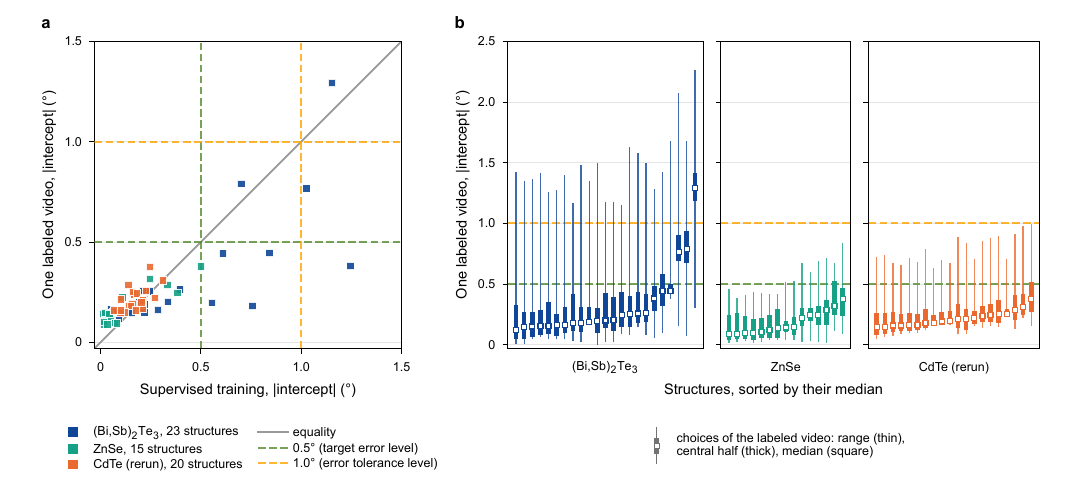}
\caption{\textbf{Label-free training with one labeled video under LOSO evaluation.} \textbf{(a)} Each marker is one holdout structure. The horizontal axis gives its per-structure error after supervised training, the vertical axis that after label-free training for a typical labeled video. Lower is better on both axes, and on the gray line both trainings give the same error. Markers below the gray line indicate a lower error after label-free training. \textbf{(b)} Per-structure error after label-free training for every choice of the labeled video, one column per holdout structure. Every video of the training and validation structures of a fold is one choice. The thin line spans all choices, the thick bar their central half, and the square marks the median, the value in (a). Colors and the dashed target error level ($0.5^\circ$, green) and error tolerance level ($1.0^\circ$, light orange) apply to both panels. The survival of every holdout structure after both trainings is given in Table~S10.}\label{fig:labelfree}
\end{figure}

Under LOSO evaluation, the mean intercept error for a typical labeled video differs from that after supervised training by at most $0.1^\circ$ in all three systems (Figures~\ref{fig:ladder}a and~\ref{fig:labelfree}a, Table~S10). It is $0.10^\circ$ lower on (Bi,Sb)$_2$Te$_3$ and $0.04^\circ$ higher on ZnSe and on the CdTe rerun. On ZnSe the mean intercept error is $0.18^\circ$ [0.14, 0.23] against $0.14^\circ$ [0.07, 0.22], with 99.2\% of frames retained after both trainings. On the CdTe rerun it is $0.21^\circ$ [0.19, 0.24] against $0.17^\circ$ [0.15, 0.20], with 98.8 against 99.1\% retained. Paired per structure, label-free minus supervised training is $+0.04^\circ$ [$-0.00$, $+0.08$] on ZnSe and $+0.04^\circ$ [$+0.02$, $+0.07$] on the CdTe rerun. Every structure of both systems lies within the target error level, and the direction output was correct for every holdout video.

On (Bi,Sb)$_2$Te$_3$ the mean intercept error after label-free training lies below that after supervised training, $0.32^\circ$ [0.22, 0.44] against $0.42^\circ$ [0.28, 0.58], with 97.0 against 96.2\% of frames retained. Paired per structure, label-free minus supervised training is $-0.10^\circ$ [$-0.21$, $-0.02$]. Most of this difference comes from two structures, and without both it is $-0.05^\circ$ [$-0.11$, $+0.01$]. It is therefore not read as a higher accuracy of label-free training. After label-free training 20 of the 23 structures lie within the target error level and 22 within the error tolerance level, against 15 and 20 after supervised training. The direction output was never wrong after label-free training either (SI, Section~S5).

\subsection{Label-free training with fewer training structures and with three labeled videos}\label{sec:lfladder}

Section~\ref{sec:ladder} showed that, with 7 training structures, the mean intercept error after supervised training lies below the target error level in all three systems. To examine whether this also holds after label-free training, the network was trained label-free on the same partitions. Down to 7 training structures, the mean intercept errors of the two trainings differ by at most $0.04^\circ$ on ZnSe and the CdTe rerun, at survivals within 0.4 percentage points (Figure~\ref{fig:ladder}, Table~S11). The interval of this difference includes zero at every $p$ on ZnSe, and on the CdTe rerun only at $p = 10$. At $p = 7$ the mean intercept error for a typical labeled video is $0.40^\circ$ on (Bi,Sb)$_2$Te$_3$, $0.21^\circ$ on ZnSe and $0.30^\circ$ on the CdTe rerun, below the target error level in all three systems. The postprocessing then retains 91.8, 96.1 and 93.0\% of the frames. In every fold and partition, each holdout structure of these two systems lies within the error tolerance level for a typical labeled video. On (Bi,Sb)$_2$Te$_3$ the mean intercept error after label-free training lies $0.02^\circ$ to $0.10^\circ$ below that after supervised training at $p = 7$ to 20. The interval of this difference excludes zero at $p = 10$, 15 and 17, and the survival after label-free training is 0.1 percentage points lower to 1.5 higher. Averaged over its partitions at each $p$, one (Bi,Sb)$_2$Te$_3$ holdout structure lies above the error tolerance level at every $p$ and under LOSO evaluation, at $1.16^\circ$ to $1.50^\circ$ with 92.6 to 100.0\% of its frames retained. It does so after supervised training as well, under LOSO evaluation and at five of the six values of $p$.

With three labeled videos the mean intercept error under LOSO evaluation is $0.16^\circ$ on ZnSe and $0.19^\circ$ on the CdTe rerun, against $0.18^\circ$ and $0.21^\circ$ with one labeled video, at the same survival. The difference from supervised training is then about half as large on ZnSe and the CdTe rerun, about $0.02^\circ$ (Table~S10). A part of the difference with one labeled video thus comes from the error of that video's offset. What remains may include the effect of the different checkpoint criteria of the two trainings, described in Section~\ref{sec:evaluation}, and is not assigned to a cause. The reading error of the labeled video enters once, through its offset, and shifts every later estimate by the same amount. This video should therefore be read blind several times, as described for (Bi,Sb)$_2$Te$_3$ in Section~\ref{sec:labels}. On (Bi,Sb)$_2$Te$_3$ the mean intercept error with three labeled videos is $0.29^\circ$ [0.19, 0.42] against $0.32^\circ$ with one, at the same survival of 97.0\%. Three labeled videos minus supervised training is $-0.13^\circ$ [$-0.24$, $-0.05$] there.

\subsection{Starting offsets of label-free training}\label{sec:lfcost}

The starting offsets from the single-video networks, described in Section~\ref{sec:lfmethods}, were tested against random ones. For this, the partitions of ZnSe ($p = 7$, 10 and 12) and the CdTe rerun ($p = 7$, 10, 12, 15 and 17) were also trained from random starting offsets, held fixed for five epochs. We counted the partitions in which the estimate for a holdout structure ended more than $5^\circ$ from its reference. An error of this size is not a gradual loss of accuracy. It means that the training did not bring all videos to one azimuth origin, so the origin set by the labeled video does not hold for that structure. With random starting offsets there were 4 such partitions among the 30 of ZnSe and 6 among the 50 of the CdTe rerun (Table~S12). With the starting offsets from the single-video networks there was none. Under LOSO evaluation neither start gave such a case. The two trainings also differ in the epoch from which the offsets are trained, and Table~S12 gives the counts for random starting offsets held fixed for one epoch as well. On (Bi,Sb)$_2$Te$_3$ only the starting offsets from the single-video networks were trained, and no such case occurred in its 60 partitions ($p = 7$ to 20) or its 23 LOSO folds.

\subsection{Summary and cost of label-free training}\label{sec:lfsummary}

In the current work we introduce an advance of our method that decreases the manual input from the operator in the preparatory tasks, i.e. reduces the labeling effort of the training data. One reference frame, read in a single video, replaces one in every training video. Under LOSO evaluation, the mean intercept error with a typical labeled video lies $0.04^\circ$ above that after supervised training on ZnSe and the CdTe rerun, at survivals within 0.4 percentage points. On ZnSe the interval of this difference includes zero. With three labeled videos the difference is about half as large in both systems, so a part of it comes from the error of the single labeled video's offset. On (Bi,Sb)$_2$Te$_3$ the mean intercept error with a typical labeled video lies $0.10^\circ$ below that after supervised training, at a survival 0.8 percentage points higher. Most of this difference comes from two structures, so it should not be read as a higher accuracy of label-free training. It needs to be noted, however, that for a laboratory label-free training lowers the cost of a new system in labels, not in data. The recordings are still needed, and the training takes longer, because one network is first trained on each training video alone. For training sets of the size used here, 59 to 151 videos, this adds about 4 to 8 h on one graphics processing unit to a training of about 1 h (SI, Section~S13). In return, one carefully read reference frame in a single video replaces a reading in every training video.

\subsection{Comparison with other approaches to azimuth estimation}\label{sec:prior}

Per frame, our regressor errs less than the closest related work, that of Khaireh-Walieh et al.\ \cite{walieh_2025}, although on a folded angle and at about 1 RPM instead of 12. In that work, the authors regress the stage angle of a rotating GaAs(100) wafer from stacks of six consecutive frames to assemble azimuthal maps. The per-frame error reported there has a standard deviation of $1.48^\circ$ at 12 RPM. Our bare MAE of 0.56--$0.74^\circ$ was measured on holdout structures against operator-read reference frames. For a zero-mean normal error, whose MAE is 0.8 of its standard deviation, it is about one half to two thirds of the MAE implied by that $1.48^\circ$.

Another related approach is the mirror-symmetry scan of Haque et al.\ \cite{Haque_2026_acs}, which needs no training. It locates one azimuth of a stepped stage, not the azimuth of every frame of a rotating substrate. It is demonstrated in that work for the $[110]$ azimuth of a SrTiO$_3$(001) substrate in a pulsed laser deposition chamber. No error of the located azimuth is reported there, so its accuracy cannot be compared with our mean intercept error of 0.14--$0.42^\circ$. The requirements differ as well. The scan needs software control of the stage and the camera, and an approximate stage angle as the center of the scan range. Our framework needs recordings of the material system for training and labeled videos, every training video for supervised training or a single one for label-free training. It estimates the azimuth while the substrate rotates continuously.

\subsection{Scope of the results}\label{sec:scope}

The recordings used in this work cover flat, streaky growth only. Symmetry-equivalent azimuths, one folding period apart, are not distinguished. The postprocessing assumes a constant, known rotation rate. On videos with at least three full turns, the drift of the per-turn intercepts corresponds to a rotation-rate error of 0.004\% on (Bi,Sb)$_2$Te$_3$ in the median video (SI, Section~S7).

\section{Conclusions}\label{sec:conclusions}

We have shown that the framework for estimating the crystallographic azimuth of a rotating substrate from RHEED video, introduced for CdTe \cite{Turowski_2026}, transfers across materials, as demonstrated for (Bi,Sb)$_2$Te$_3$/Si(111) and ZnSe/GaAs(111)A. ZnSe was grown in a chamber of another manufacturer. Each system needs a retraining on its own recordings, with the folding period as the only system-specific parameter. Under LOSO evaluation the mean intercept error is $0.42^\circ$ on (Bi,Sb)$_2$Te$_3$ and $0.14^\circ$ on ZnSe. With 7 training structures the errors are $0.42^\circ$ and $0.20^\circ$, with 90.9 and 96.1\% of frames retained, down from 96.2 and 99.2\%. Most of the error is a constant of the structure, which can originate from the estimator and from the operator's reading of the reference frames.

The second result is label-free training. The network is trained without any reference frame, and one labeled video, i.e. one reference frame read by the operator, fixes the azimuth origin afterwards. Under LOSO evaluation the mean intercept error then differs from that after supervised training by at most $0.1^\circ$ in all three systems, and the fractions of frames retained differ by at most 0.8 percentage points. The price is training time, because one network is first trained on each training video alone.

Applying the framework to a new material and chamber requires a retraining on the system's own recordings and the folding period of its surface symmetry. For supervised training, every training video must be labeled before the training. For label-free training, a single labeled video is sufficient. Because the calibration changes no weight of the network, this video can later be replaced by another one without retraining.

\section*{Supporting Information}

\begin{itemize}[nosep]
\item Datasets, growth conditions and per-structure results, obstructed frames, reading precision of the reference frames, minor changes to the framework and the CdTe rerun, rotation direction and estimates before a full turn, partition series, composition of the error, input variant and backbone, manipulation tests at inference, evaluation across material systems without retraining, start weights from another material system, label-free training, settings and computing environment (PDF)
\end{itemize}

\section*{Acknowledgments}
This research was supported by the ``MagTop'' project (FENG.02.01-IP.05-0028/23) carried out within the ``International Research Agendas'' programme of the Foundation for Polish Science co-financed by the European Union under the European Funds for Smart Economy 2021-2027 (FENG).

Publication subsidized from the state budget within the framework of the programme of the Minister of Science (Polska) called Polish Metrology II project no. PM-II/SP/0012/2024/02, amount of subsidy 944,900.00 PLN, total value of the project 944,900.00 PLN.

The authors acknowledge the financial support provided by the Polish Ministry of Science and Higher Education through the SPUB subsidy for financing the maintenance of the Molecular Beam Epitaxy (MBE) Laboratory of Semiconductor Nanostructures (31/623767/SPUB/SP/2025).

A large language model was used as described in the Experimental section.

\section*{Data availability}
The CdTe dataset is available in the Zenodo repository \cite{Turowski_2026_data}. The (Bi,Sb)$_2$Te$_3$ dataset is available in the Zenodo repository \cite{Turowski_2026_data_BST}. The ZnSe dataset is available in the Zenodo repository \cite{Turowski_2026_data_ZnSe}.

\section*{Author contributions}
B. T. conceptualized the study, developed the methodology and software, performed the formal analysis, validation and visualization, and drafted the original manuscript. Z. K.-M., W. Z. and P. W. were responsible for experimental data acquisition. T. W. secured the funding, provided scientific oversight of the project and contributed to setting the research direction. M. M. W. supervised the project and contributed to the methodology, formal analysis, validation and drafting of the original manuscript. All authors participated in the discussions, reviewed the manuscript and approved the final version.

\section*{Notes}
All authors declare no financial or non-financial competing interests.

\bibliographystyle{achemso}
\bibliography{bibliography}

\end{document}


\makeatletter\immediate\write\@auxout{\string\citation{achemso-control}}\makeatother%
\providecommand*{\doi}[1]{\href{https://doi.org/#1}{\nolinkurl{#1}}}%

\maketitle

This Supporting Information (SI) follows the order of the main text, whose terms it uses. Sections~\ref{si:datasets} to~\ref{si:cdte} give the data, the reading precision of the reference frames and the minor changes of procedure. Sections~\ref{si:direction} to~\ref{si:startweights} give the tables and analyses behind the results of supervised training. Section~\ref{si:labelfree} gives the settings and the results of label-free training, and Section~\ref{si:settings} the settings common to all material systems and the computers. Abbreviations: reflection high-energy electron diffraction (RHEED), leave-one-structure-out (LOSO), mean absolute error (MAE), revolutions per minute (RPM), graphics processing unit (GPU). Intervals are 95\% percentile bootstrap intervals over structures unless stated otherwise. Counts, ranges over the six combinations of input variant and backbone and medians over networks or partitions are descriptive.

\section{Datasets, growth conditions and per-structure results}\label{si:datasets}

Tables~\ref{tab:si_per_structure_bst} and~\ref{tab:si_per_structure_p1v3} list every structure of the two new datasets with its growth conditions, videos, frames and LOSO result for the selected combination.

\textbf{(Bi,Sb)$_2$Te$_3$.} The dataset holds 23 structures, 59 videos and 133,321 frames \cite{Turowski_2026_data_BST}, all recorded at 1 RPM between March and August 2026. The displayed pattern was captured from kSA 400 for the six structures of March and April and from Allied Vision Vimba for the 17 later ones. A video holds one to several rotations, and 49 of the 59 videos hold two or more full turns.

\textbf{ZnSe.} The dataset holds 15 structures, 69 videos and 135,621 frames \cite{Turowski_2026_data_ZnSe}, recorded between 3 November and 3 December 2021 at 60 frames per second. A video holds about one rotation, or 4 to 13. Three of the 15 structures were grown on two pieces cut from one GaAs(111)A wafer and mounted together on one holder (marked in Table~\ref{tab:si_per_structure_p1v3}). A (111) wafer cleaves into triangular pieces, and one piece was mounted rotated by $120^\circ$ relative to the other. When the beam passes from one piece to the other during a rotation, the pattern jumps to the one that the first piece shows $120^\circ$ away. This angle equals the folding period of ZnSe, so the folded label of a frame is the azimuth of the piece under the beam. The stored labels are not folded, and in these three structures they are meaningful only modulo $120^\circ$.

\textbf{CdTe.} The CdTe dataset is the deposited dataset of our previous work \cite{Turowski_2026}, with 20 structures, 151 videos of one rotation each and 133,490 frames \cite{Turowski_2026_data}. Its selection is described there, and its per-structure results after supervised training are listed in Table~\ref{tab:si_lf_loso}.

\begin{table}[htbp]
\caption{Per-structure results and growth conditions for (Bi,Sb)$_2$Te$_3$. The results are those of the selected combination, each structure the holdout in turn. Quantities as defined in Section~2.5 of the main text. Signed intercept: circular mean of the signed intercepts of the structure's videos. The last row is over all structures: mean $|$intercept$|$ with the 95\,\% bootstrap interval, survival pooled over all frames, bare MAE averaged over structures. Growth conditions: the Sb$_2$Te$_3$/Bi$_2$Te$_3$ beam-equivalent-pressure (BEP) ratio (Sb/Bi) and the BEP of the Te and Cr cells in $10^{-6}$ and $10^{-9}$~Torr. $T_\mathrm{TC}$ is the thermocouple reading of the substrate heater during growth and $T_\mathrm{b}$ the band-edge substrate temperature at the growth setpoint, both in $^\circ$C. $T_\mathrm{b}$ was measured with the kSA BandiT system before growth, and a dash marks a $T_\mathrm{b}$ that was not measured or a Te cell that was not used. All films were doped with Cr and grown on intrinsic, on-axis Si(111) wafers, whose native oxide was removed by etching in hydrofluoric acid.}
\label{tab:si_per_structure_bst}
\footnotesize
\setlength{\tabcolsep}{3pt}
\begin{tabular}{@{}c@{}}\setbox0=\hbox{%
\begin{tabular}{lrrrlllccccc}
\toprule
Structure & Videos & Frames & Survival & \shortstack[l]{\strut per-structure\\{}\strut error} & \shortstack[l]{\strut signed\\{}\strut intercept} & \shortstack[l]{\strut bare\\{}\strut MAE} & Sb/Bi & Te & Cr & $T_\mathrm{TC}$ & $T_\mathrm{b}$ \\
\midrule
V031326A & 3 & 5,839 & 69.1\% & $1.24^\circ$ & $-1.24^\circ$ & $2.43^\circ$ & 1.39 & -- & 0.45 & 370 & -- \\
V031326B & 3 & 6,108 & 78.1\% & $0.84^\circ$ & $+0.84^\circ$ & $2.00^\circ$ & 1.30 & -- & 0.12 & 370 & -- \\
V033026A & 2 & 8,238 & 99.8\% & $1.15^\circ$ & $-1.15^\circ$ & $1.16^\circ$ & 0.75 & 0.30 & 0.52 & 370 & -- \\
V033126A & 1 & 4,180 & 99.4\% & $0.61^\circ$ & $+0.61^\circ$ & $0.73^\circ$ & 0.91 & 0.61 & 0.72 & 370 & -- \\
V042226A & 2 & 8,279 & 100.0\% & $0.16^\circ$ & $+0.16^\circ$ & $0.37^\circ$ & 1.30 & -- & 0.51 & 390 & -- \\
V042226B & 1 & 4,109 & 100.0\% & $0.76^\circ$ & $+0.76^\circ$ & $0.80^\circ$ & 1.25 & -- & 0.51 & 410 & -- \\
V070626A & 1 & 781 & 99.7\% & $1.03^\circ$ & $+1.03^\circ$ & $1.03^\circ$ & 1.11 & -- & 1.79 & 430 & 245 \\
V070726A & 2 & 3,255 & 100.0\% & $0.05^\circ$ & $-0.05^\circ$ & $0.19^\circ$ & 1.04 & -- & 0.91 & 350 & 260 \\
V070726B & 3 & 7,497 & 99.9\% & $0.09^\circ$ & $+0.09^\circ$ & $0.27^\circ$ & 0.81 & -- & 0.82 & 350 & 260 \\
V070926A & 2 & 8,446 & 92.1\% & $0.07^\circ$ & $-0.06^\circ$ & $0.78^\circ$ & 0.75 & -- & 0.75 & 385 & 320 \\
V070926B & 1 & 4,208 & 88.3\% & $0.55^\circ$ & $-0.55^\circ$ & $1.12^\circ$ & 0.94 & -- & 0.78 & 370 & 297 \\
V071626A & 3 & 5,950 & 99.8\% & $0.70^\circ$ & $-0.70^\circ$ & $0.72^\circ$ & 0.61 & -- & 0.69 & 350 & 238 \\
V071626B & 2 & 4,864 & 99.1\% & $0.22^\circ$ & $+0.10^\circ$ & $0.48^\circ$ & 0.67 & -- & 0.50 & 350 & 240 \\
V071626C & 2 & 4,922 & 99.9\% & $0.29^\circ$ & $+0.29^\circ$ & $0.43^\circ$ & 0.75 & -- & 0.52 & 350 & 242 \\
V072226A & 3 & 7,438 & 100.0\% & $0.21^\circ$ & $+0.21^\circ$ & $0.28^\circ$ & 0.62 & -- & 0.62 & 330 & 224 \\
V072226B & 3 & 7,415 & 99.4\% & $0.34^\circ$ & $-0.34^\circ$ & $0.47^\circ$ & 0.61 & -- & 0.51 & 305 & 203 \\
V072226C & 3 & 7,455 & 100.0\% & $0.15^\circ$ & $-0.15^\circ$ & $0.31^\circ$ & 0.56 & -- & 0.52 & 330 & 226 \\
V081926A & 4 & 8,330 & 100.0\% & $0.19^\circ$ & $-0.19^\circ$ & $0.27^\circ$ & 0.60 & 1.62 & 1.13 & 310 & 200 \\
V081926B & 4 & 2,689 & 99.9\% & $0.25^\circ$ & $+0.25^\circ$ & $0.32^\circ$ & 0.59 & 2.98 & 0.87 & 310 & 197 \\
V081926C & 3 & 2,245 & 96.1\% & $0.40^\circ$ & $+0.40^\circ$ & $0.66^\circ$ & 0.59 & 3.46 & 1.03 & 305 & 204 \\
V082526A & 3 & 5,171 & 98.8\% & $0.22^\circ$ & $-0.22^\circ$ & $0.54^\circ$ & 0.22 & 3.75 & 1.87 & 310 & 205 \\
V082526B & 4 & 4,519 & 90.3\% & $0.17^\circ$ & $-0.15^\circ$ & $0.94^\circ$ & 0.31 & 2.91 & 1.87 & 310 & 203 \\
V082526C & 4 & 11,383 & 99.9\% & $0.06^\circ$ & $+0.00^\circ$ & $0.30^\circ$ & 0.33 & 1.44 & 1.87 & 305 & 203 \\
\midrule
all structures & 59 & 133,321 & 96.2\% & $0.42^\circ$ [0.28, 0.58] & -- & $0.72^\circ$ & -- & -- & -- & -- & -- \\
\botrule
\end{tabular}}%
\ifdim\wd0>\textwidth\resizebox{\textwidth}{!}{\box0}\else\box0\fi\end{tabular}
\end{table}
\begin{table}[htbp]
\caption{Per-structure results and growth conditions for ZnSe. The results are those of the selected combination, each structure the holdout in turn. Quantities as defined in Section~2.5 of the main text. Signed intercept: circular mean of the signed intercepts of the structure's videos. The last row is over all structures: mean $|$intercept$|$ with the 95\,\% bootstrap interval, survival pooled over all frames, bare MAE averaged over structures. Growth conditions: the Se/Zn beam-equivalent-pressure (BEP) ratio and the thermocouple reading $T_\mathrm{TC}$ of the substrate heater during growth. The growth temperature, and with it $T_\mathrm{TC}$, was varied between structures. All 15 structures were grown in November and December 2021 on GaAs(111)A with a $5^\circ$ off-cut toward the $[\bar{1}\bar{1}2]$ direction. The structures marked $^{\ast}$ were grown on two pieces of one wafer, one rotated by $120^\circ$ relative to the other. The native oxide was removed at a thermocouple reading of 1,100--1,150~$^\circ$C, which corresponds to about 540~$^\circ$C, the thermal oxide-desorption temperature of epi-ready GaAs(111)A \cite{Fuster_2013}.}
\label{tab:si_per_structure_p1v3}
\footnotesize
\setlength{\tabcolsep}{3pt}
\begin{tabular}{@{}c@{}}\setbox0=\hbox{%
\begin{tabular}{lrrrlllcc}
\toprule
Structure & Videos & Frames & Survival & \shortstack[l]{\strut per-structure\\{}\strut error} & \shortstack[l]{\strut signed\\{}\strut intercept} & \shortstack[l]{\strut bare\\{}\strut MAE} & \shortstack[l]{\strut Se/Zn\\{}\strut BEP} & \shortstack[l]{\strut $T_\mathrm{TC}$\\{}\strut ($^\circ$C)} \\
\midrule
P110321A & 7 & 19,983 & 100.0\% & $0.01^\circ$ & $+0.00^\circ$ & $0.31^\circ$ & 2.11 & 750 \\
P110421A & 7 & 9,103 & 99.3\% & $0.25^\circ$ & $-0.24^\circ$ & $0.57^\circ$ & 1.39 & 800 \\
P110521A & 6 & 9,834 & 99.2\% & $0.02^\circ$ & $-0.01^\circ$ & $0.44^\circ$ & 3.44 & 750 \\
P110921A & 4 & 8,212 & 100.0\% & $0.05^\circ$ & $-0.05^\circ$ & $0.40^\circ$ & 4.60 & 750 \\
P111021A$^{\ast}$ & 6 & 10,047 & 98.8\% & $0.11^\circ$ & $+0.11^\circ$ & $0.64^\circ$ & 2.74 & 750 \\
P111721A & 6 & 9,887 & 100.0\% & $0.33^\circ$ & $+0.33^\circ$ & $0.44^\circ$ & 3.48 & 850 \\
P111821A & 6 & 9,913 & 99.8\% & $0.02^\circ$ & $-0.02^\circ$ & $0.36^\circ$ & 3.59 & 800 \\
P112321A & 3 & 6,653 & 100.0\% & $0.07^\circ$ & $+0.07^\circ$ & $0.27^\circ$ & 2.54 & 750 \\
P112421A & 3 & 6,558 & 99.8\% & $0.04^\circ$ & $-0.04^\circ$ & $0.37^\circ$ & 2.16 & 750 \\
P112421B$^{\ast}$ & 2 & 4,526 & 95.2\% & $0.50^\circ$ & $+0.50^\circ$ & $1.74^\circ$ & 2.16 & 750 \\
P112621A & 4 & 8,316 & 99.2\% & $0.16^\circ$ & $-0.16^\circ$ & $0.47^\circ$ & 2.20 & 750 \\
P112921A & 3 & 6,939 & 100.0\% & $0.02^\circ$ & $+0.00^\circ$ & $0.33^\circ$ & 2.13 & 730 \\
P113021A & 4 & 7,956 & 100.0\% & $0.38^\circ$ & $+0.38^\circ$ & $0.41^\circ$ & 2.19 & 730 \\
P120221A & 4 & 7,604 & 100.0\% & $0.03^\circ$ & $-0.01^\circ$ & $0.33^\circ$ & 1.40 & 750 \\
P120321A$^{\ast}$ & 4 & 10,090 & 94.7\% & $0.08^\circ$ & $+0.08^\circ$ & $1.31^\circ$ & 2.93 & 750 \\
\midrule
all structures & 69 & 135,621 & 99.2\% & $0.14^\circ$ [0.07, 0.22] & -- & $0.56^\circ$ & -- & -- \\
\botrule
\end{tabular}}%
\ifdim\wd0>\textwidth\resizebox{\textwidth}{!}{\box0}\else\box0\fi\end{tabular}
\end{table}

\begin{figure}[htbp]
\centering
\includegraphics[width=\textwidth]{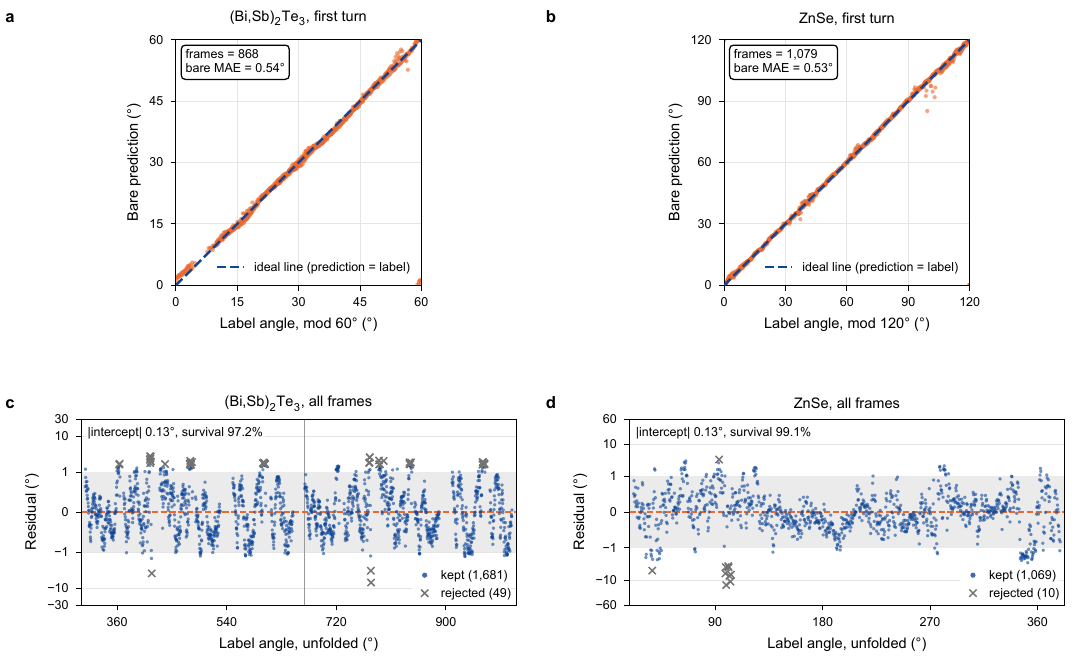}
\caption{\textbf{Bare predictions and residuals of one holdout video per new material system.} \textbf{(a,b)} Bare predictions $NN(P_k)$ (orange points) against the labels $\alpha_k$ over the first turn, (Bi,Sb)$_2$Te$_3$ (a) and ZnSe (b), axes folded to the period. The blue dashed line is the ideal line, where the prediction equals the label. Insets give the first turn's frame count and bare MAE. \textbf{(c,d)} Residuals of all frames about the line of slope $\pm1$ through the video's intercept, against the unfolded label, with retained frames as blue points, rejected as gray crosses. The orange dashed line marks zero residual and the gray band $\pm 1^\circ$, beyond which the axis is logarithmic. Solid vertical lines in (c) mark turns, and the ZnSe video spans one turn. Gaps are excised obstructions. Panels (c) and (d) give the intercept error and the survival.}\label{fig:holdout}
\end{figure}

The holdout videos of Figure~\ref{fig:holdout} are not best cases: each was taken from a structure near its system's median per-structure error, at a survival near the pooled one.

\FloatBarrier

\section{Obstructed frames}\label{si:obstructions}

Obstructed frames were removed per video, before training and evaluation, with masks from an automatic scan of the shadow edge. In the Veeco chamber each of the three fingers of the holder blacks out the beam once per rotation and crosses the view once, so both kinds of window recur every $120^\circ$. The center of a crossing lies about $52^\circ$ after that of its blackout. Around a blackout the removed window spans $5.7^\circ$ of rotation in the median. A crossing window spans $22.0^\circ$, the detected shadow widened by five frames ($1.7^\circ$) on each side. In the two most strongly tilted structures the beam also left the sample once per rotation and the direct beam reached the screen, and one window of $112$--$125^\circ$ per rotation was removed there. The exposure rule of our previous work \cite{Turowski_2026} removed further dark frames. Over the 59 videos the masks removed 49,561 frames and the exposure rule 1,807 frames, which left 133,321. The labels are folded to $60^\circ$. Where a crossing ends more than $60^\circ$ after the blackout of the same finger began, the two windows together remove the same folded angles in all six sectors of a rotation. These angles are then missing from the whole video. Measured between consecutive retained folded angles, the largest gap is $3.0^\circ$ in the median video and at most $5.3^\circ$, against one frame ($0.33^\circ$) without masks. The gap sits at the same folded angle in all videos of a structure but moves between structures. Pooled over the 59 videos, every folded angle is covered (largest gap $0.04^\circ$). The CdTe rerun kept the obstruction handling of our previous work.

For ZnSe, the dark passages caused by the holder or by the beam leaving the sample were marked by hand on every video. On the frame grid used for the dataset, 1,877 marked frames and 1,375 frames failing the exposure rule were skipped. In neither system was a window of the pattern itself excised.

\section{Reading precision of the reference frames}\label{si:labels}

The precision of one reading was measured for each material system from repeated blind readings of the same videos. The three figures come from different protocols, so they are neither pooled nor compared. Their intervals are chi-square intervals of a pooled standard deviation.

For (Bi,Sb)$_2$Te$_3$, one video of each of 14 structures, drawn at random, was read blind at four symmetry-equivalent azimuths. The four azimuths were assumed to lie exactly $60^\circ$ apart, so the four readings of a video check each other, and a video whose readings disagreed was read again. The pooled within-video standard deviation of one reading is $0.31^\circ$ (56 readings, 95\% confidence interval $0.26$--$0.39^\circ$). Against the four-reading mean, the stored reference of the same 14 videos scatters by $0.61^\circ$. After correction for the uncertainty of that mean, the error of one stored reference is $0.58^\circ$.

For ZnSe, the operator read 18 videos blind, each at seven consecutive positions $30^\circ$ apart, i.e. both principal azimuths at their equivalent positions. The standard deviation of one reading about the mean of its azimuth is $0.38^\circ$. About the mean of its video it is $0.56^\circ$, because the two principal azimuths carry systematic reading biases of up to $1^\circ$ relative to each other. The CdTe figure, $0.18^\circ$, is the single-reading repeatability of our previous work, from two readings one turn apart in 14 videos \cite{Turowski_2026}.

\section{Minor changes to the framework and the CdTe rerun}\label{si:cdte}

Six of the seven minor changes to the framework concern the procedure. They are described here under the numbers (i) to (vi), with which Section~2.6 of the main text lists them. The seventh, the three-frame input, is treated in Section~\ref{si:ablation}. Supervised and label-free training use all six. None was tuned per material system, and none is claimed to change the accuracy.

(i) Region of interest. The region of interest was one box per structure for (Bi,Sb)$_2$Te$_3$ and ZnSe, applied to all its videos. The aspect ratio of the box was kept constant, at that of the network input ($96\times56$ pixels). For ZnSe the box has one size, and the pattern's placement shifts between the videos of a structure by up to about 6\% of the box width, which the spatial augmentation covers. For (Bi,Sb)$_2$Te$_3$ the box size and placement follow the grower's capture setup of the structure. The CdTe rerun kept the proportional crop of the previous work.

(ii) Standardization. The standardization uses the mean and standard deviation of all retained frames of a dataset, where the previous work used those of each fold's training split. The holdout structure thus contributes to these two numbers, and nothing else of it enters its fold.

(iii) Validation structures. The two validation structures of a LOSO fold are chosen at random, as in the previous work, but from one order shared by all folds. The structures are put in one random order from the training seed (Table~\ref{tab:si_settings_common}). The fold that holds out a structure validates on the next two structures in this order. After the last structure, the order continues with the first. Each structure thus validates exactly twice over the folds and never in its own fold, which weights the structures equally in the checkpoint selection.

(iv) Trimming thresholds. The postprocessing of the previous work trims in two passes, at $10^\circ$ and then at $5^\circ$. These thresholds are scaled with the period, to $6.67^\circ$ and $3.33^\circ$ at $120^\circ$ and, rounded up, to $4^\circ$ and $2^\circ$ at $60^\circ$. They were not tuned. The result does not depend on this choice. For the frame-wise variant on (Bi,Sb)$_2$Te$_3$, the mean intercept error is $0.45^\circ$ with the pair used (96.6\% of frames retained). It is $0.45^\circ$ with the unrounded pair, $3.33^\circ$ and $1.67^\circ$ (95.4\%), and $0.44^\circ$ with the pair of the previous work (99.1\%).

(v) One intercept per video. One intercept is estimated per video from all its unobstructed frames, instead of the $180^\circ$ windows of the previous work. Averaging instead the intercepts of a video's single turns of at least 100 frames changes the mean intercept error by less than $0.01^\circ$ on (Bi,Sb)$_2$Te$_3$ and ZnSe. This holds with either backbone, paired over structures on the same videos. The two coincide on the CdTe rerun, whose videos hold one turn each.

(vi) Rotation direction. With one intercept per video, point (v), the direction is also decided on the whole video. Both slope signs are trimmed over the whole video, and the sign that keeps more frames gives the rotation direction. The previous work chose the sign of higher circular concentration of the untrimmed residuals in the first $180^\circ$ window. Here that concentration, taken over the whole video, only breaks a tie.

On the CdTe dataset, points (i) and (iv) leave the procedure of the previous work unchanged, so the rerun tests the other four. With the raw variant and ResNet-50, the rerun gives a mean intercept error of $0.18^\circ$ [0.15, 0.21] under LOSO evaluation, with 98.6\% of frames retained. Its bare MAE is $0.83^\circ$. The previous work reported $0.18^\circ$ [0.15, 0.21], 98.6\% and $0.91^\circ$, as a mean over its 151 videos \cite{Turowski_2026}. Paired over the 20 structures, the intercept error of the rerun minus that of the published network is less than $0.01^\circ$ [$-0.01$, $+0.02$], so no difference is resolved.

The CdTe dataset was also rerun with the other five combinations of input variant and backbone (Table~\ref{tab:ablation}). Under LOSO evaluation the six combinations lie between $0.16^\circ$ and $0.20^\circ$, with 98.1--99.1\% of frames retained.

\section{Rotation direction and estimates before a full turn}\label{si:direction}

The direction output of the temporal variant never gave the wrong sign, in any of the three material systems, with either backbone or in either playback direction. Its failures are undecided videos, whose mean direction output is below 0.5 in magnitude. After supervised training with the selected combination, the output was correct for 54 of the 59 (Bi,Sb)$_2$Te$_3$ videos and undecided for five. It was correct for all 69 ZnSe videos and all 151 videos of the CdTe rerun. After label-free training with the selected combination under LOSO evaluation, the output was correct for 58 of the 59 (Bi,Sb)$_2$Te$_3$ holdout videos and undecided for one. It was correct for every holdout video of ZnSe and of the CdTe rerun.

The postprocessing applied to the first $180^\circ$ of a video gives the estimate available before a turn is complete. It was compared with the intercept of the whole first turn, over the videos with a full first turn. Turns are counted from the first frame of the video. A turn is full if the recording covers all $360^\circ$ of it, apart from gaps no wider than the widest gap that the removal of obstructed frames leaves in that video. Only turns cut short by an end of the recording are thereby excluded. Over 58 (Bi,Sb)$_2$Te$_3$ videos, 35 ZnSe videos and 151 videos of the CdTe rerun, the two intercepts differ by a median of $0.03^\circ$, $0.10^\circ$ and $0.04^\circ$. In 95\% of the videos they differ by at most $0.25^\circ$, $0.22^\circ$ and $0.11^\circ$. In the median video the first $180^\circ$ retains all frames.

\section{Partition series}\label{si:ladder}

Table~\ref{tab:si_ladder} gives every step of the partition series of the selected combination for the three systems. $N$ counts the distinct holdout structures and $n$ the holdout evaluations, so that a video held out by $k$ partitions counts $k$ times. At $p = 17$ and 20 the ten partitions of (Bi,Sb)$_2$Te$_3$ did not hold out every structure, and $N$ falls to 22 and 20. The same holds for ZnSe at $p = 12$, with $N = 13$, and for the CdTe rerun at $p = 15$ and 17, with $N = 19$ and 17.

Three (Bi,Sb)$_2$Te$_3$ structures lie beyond the error tolerance level ($\pm1^\circ$) at four or more of the seven steps, the three that lie beyond it under LOSO evaluation (Table~\ref{tab:si_per_structure_bst}). One of them lies beyond the level at every step except $p = 15$, and it is the structure that lies beyond it after label-free training as well.

\begin{table}
\caption{Partition series of the selected combination for the three systems. $p$: structures used for training, two of them for validation. Ten partitions per $p$. The last row of each system is the LOSO endpoint. $N$: distinct holdout structures. $n$: holdout evaluations, a video held out by $k$ partitions counting $k$ times. Mean $|$intercept$|$: per structure the mean of the intercept errors of its holdout evaluations, then the mean over the $N$ structures, with the 95\% percentile bootstrap interval over structures (10,000 resamples). Survival: frames retained, pooled over all evaluations. Bare MAE: mean absolute error of the single-frame predictions before the postprocessing, per structure frame-weighted, then averaged over structures. Within: structures whose per-structure error is at most the error tolerance level ($1^\circ$) or the target error level ($0.5^\circ$).}
\label{tab:si_ladder}
\setlength{\tabcolsep}{4pt}
\begin{tabular}{lrrllrll}
\toprule
\shortstack[l]{\strut $p$ (of which\\{}\strut 2 validation)} & $N$ & $n$ & \shortstack[l]{\strut mean $|$intercept$|$\\{}\strut [95\,\% CI]} & survival & \shortstack[l]{\strut bare\\{}\strut MAE} & \shortstack[l]{\strut within\\{}\strut $1^\circ$} & \shortstack[l]{\strut within\\{}\strut $0.5^\circ$} \\
\midrule
\multicolumn{8}{l}{\textit{(Bi,Sb)$_2$Te$_3$}} \\
7 (5 + 2) & 23 & 415 & $0.42^\circ$ [0.29, 0.58] & 90.9\% & $1.09^\circ$ & 22 of 23 & 18 of 23 \\
10 (8 + 2) & 23 & 316 & $0.48^\circ$ [0.35, 0.62] & 92.4\% & $0.97^\circ$ & 20 of 23 & 17 of 23 \\
12 (10 + 2) & 23 & 283 & $0.41^\circ$ [0.29, 0.55] & 93.2\% & $0.88^\circ$ & 21 of 23 & 16 of 23 \\
15 (13 + 2) & 23 & 210 & $0.43^\circ$ [0.30, 0.58] & 93.7\% & $0.83^\circ$ & 21 of 23 & 15 of 23 \\
17 (15 + 2) & 22 & 152 & $0.43^\circ$ [0.30, 0.59] & 96.2\% & $0.75^\circ$ & 20 of 22 & 15 of 22 \\
20 (18 + 2) & 20 & 79 & $0.41^\circ$ [0.27, 0.57] & 94.3\% & $0.75^\circ$ & 17 of 20 & 13 of 20 \\
22 (20 + 2), LOSO & 23 & 59 & $0.42^\circ$ [0.28, 0.58] & 96.2\% & $0.72^\circ$ & 20 of 23 & 15 of 23 \\
\midrule
\multicolumn{8}{l}{\textit{ZnSe}} \\
7 (5 + 2) & 15 & 374 & $0.20^\circ$ [0.14, 0.26] & 96.1\% & $1.25^\circ$ & 15 of 15 & 15 of 15 \\
10 (8 + 2) & 15 & 252 & $0.17^\circ$ [0.10, 0.25] & 99.0\% & $0.71^\circ$ & 15 of 15 & 14 of 15 \\
12 (10 + 2) & 13 & 131 & $0.16^\circ$ [0.09, 0.24] & 99.3\% & $0.59^\circ$ & 13 of 13 & 13 of 13 \\
14 (12 + 2), LOSO & 15 & 69 & $0.14^\circ$ [0.07, 0.22] & 99.2\% & $0.56^\circ$ & 15 of 15 & 15 of 15 \\
\midrule
\multicolumn{8}{l}{\textit{CdTe (rerun)}} \\
7 (5 + 2) & 20 & 977 & $0.27^\circ$ [0.23, 0.30] & 92.8\% & $2.79^\circ$ & 20 of 20 & 20 of 20 \\
10 (8 + 2) & 20 & 755 & $0.23^\circ$ [0.19, 0.26] & 95.5\% & $1.90^\circ$ & 20 of 20 & 20 of 20 \\
12 (10 + 2) & 20 & 608 & $0.19^\circ$ [0.16, 0.22] & 98.1\% & $1.25^\circ$ & 20 of 20 & 20 of 20 \\
15 (13 + 2) & 19 & 381 & $0.18^\circ$ [0.15, 0.23] & 98.1\% & $1.12^\circ$ & 19 of 19 & 19 of 19 \\
17 (15 + 2) & 17 & 225 & $0.17^\circ$ [0.14, 0.20] & 99.5\% & $0.75^\circ$ & 17 of 17 & 17 of 17 \\
19 (17 + 2), LOSO & 20 & 151 & $0.17^\circ$ [0.15, 0.20] & 99.1\% & $0.74^\circ$ & 20 of 20 & 20 of 20 \\
\botrule
\end{tabular}
\end{table}
\FloatBarrier

\section{Composition of the error}\label{si:budget}

\textit{Spread at three levels.} The spread of the signed intercepts was measured between the turns of a video, between the videos of a structure and between structures (Table~\ref{tab:si_decomposition}). For the first level, the unchanged postprocessing was applied to the LOSO predictions of each full turn of at least 100 frames, one turn at a time, with full turns as defined in Section~\ref{si:direction}. All turns of a video share one reference frame, so this spread carries no reading error. For the other two levels, the signed intercepts of the videos of a material system were decomposed with a one-way random-effects model grouped by structure, with circular means at the period. The within-structure term is the spread of the videos of a structure about their mean. The between-structure term is the spread of the per-structure constants. Its variance is the variance of the structure means minus the within-structure variance divided by the effective number of videos per structure. The intervals resample structures.

The per-structure constant dominates the error in both new material systems. On (Bi,Sb)$_2$Te$_3$ the three spreads are $0.07^\circ$, $0.18^\circ$ and $0.51^\circ$, and on ZnSe $0.06^\circ$, $0.06^\circ$ and $0.19^\circ$. The CdTe videos are single rotations and give no spread between turns. In all three material systems the reference frame of every video was read on that video. Within a structure of the two new material systems, the reference frames were in addition aligned with each other (main text, Section~2.2). The part of the reading error that these videos share therefore cancels within a structure and enters the constant. The reference frames of the CdTe videos were not aligned with each other. The within-structure spread of the CdTe rerun, $0.17^\circ$, therefore contains the reading error of each video and is not comparable with the other two.

Over the videos with at least three full turns, the per-turn intercept drifts by a median of $0.01^\circ$ per turn on (Bi,Sb)$_2$Te$_3$ (21 videos) and by less than $0.01^\circ$ on ZnSe (15 videos). Divided by $360^\circ$, these drifts correspond to errors of the assumed rotation rate of 0.0036\% and 0.0008\%.

\textit{Comparison with an independent reference.} The origin of the constant was examined on the videos that have an independent reference (Table~\ref{tab:si_swap}). For (Bi,Sb)$_2$Te$_3$ this reference is the mean of the four blind readings described in Section~\ref{si:labels}. For ZnSe it is the mean of blind rereadings by the same operator, at three or more azimuths $60^\circ$ apart. For CdTe it is the two-passage mean of the blind second reader of our previous work \cite{Turowski_2026}. One operator read both the stored and the independent references of (Bi,Sb)$_2$Te$_3$ and ZnSe. A bias common to all readings of this operator is therefore invisible to the comparison, as is a convention shared by the two CdTe readers. Moving a reference by $s$ shifts the intercept by $s$, so the intercepts were rescored against the independent reference without retraining. Let $i$ be the intercept of a video against its stored reference and $d$ the independent reference minus the stored one. Then $e = i + d$ is the intercept against the independent reference. The standard deviations $\mathrm{sd}(e)$ and $\mathrm{sd}(d)$, each with one common constant removed, are the two spreads given in the main text, and $R = \mathrm{sd}(e)/\mathrm{sd}(d)$ is their ratio. An interval of $R$ that includes 1 leaves the two shares unresolved. The intervals resample videos 20,000 times.

In none of the three material systems does the comparison separate the estimator's own error from the reading error. For the selected combination, $R$ is 0.99 [0.58, 1.81] on (Bi,Sb)$_2$Te$_3$, 0.85 [0.58, 1.36] on ZnSe and 1.27 [0.80, 1.85] on the CdTe rerun. The intervals of the mean over the six combinations include 1 as well, as do those of ZnSe and the CdTe rerun with the structure as the unit. Each material system is scored against its own independent reference, so the three ratios are not pooled.

Each of the two spreads also contains the uncertainty $s_\mathrm{ref}$ of the independent reference. The estimator's own error and the error of one stored reading follow as $\sqrt{\mathrm{sd}^2 - s_\mathrm{ref}^2}$. On (Bi,Sb)$_2$Te$_3$, with $s_\mathrm{ref} = 0.31^\circ/\sqrt{4} \approx 0.15^\circ$, the estimator's own error is $0.58^\circ$ and the error of one stored reading $0.58^\circ$, of comparable size. On ZnSe and the CdTe rerun $s_\mathrm{ref}$ is $0.23^\circ$ and $0.13^\circ$, more than half of either spread, so the two errors are not given separately there.

On (Bi,Sb)$_2$Te$_3$ the comparable size of the two errors rests on one video. Without it they are $0.60^\circ$ and $0.41^\circ$, and $R$ is 1.40 [0.98, 2.04] for the selected combination and 1.36 [0.95, 1.95] for the mean over the six combinations. Both intervals include 1.

\begin{table}
\caption{Spread of the signed intercepts at three levels, selected combination. Turn to turn: per video the standard deviation of its per-turn intercepts about their circular mean. It is pooled over the videos with two or more full turns of at least 100 frames, each weighted by its number of turns minus one. Video to video ($s_\mathrm{within}$) and structure to structure ($s_\mathrm{between}$): one-way random-effects model grouped by structure, circular at the period of each material system. Intervals: 95\% percentile bootstrap over structures (10,000 resamples). Range: minimum to maximum over the six combinations of input variant and backbone. The CdTe $s_\mathrm{within}$ contains the reading error of each video and is not comparable with the two other columns.}
\label{tab:si_decomposition}
\setlength{\tabcolsep}{5pt}
\begin{tabular}{llll}
\toprule
 & (Bi,Sb)$_2$Te$_3$ & ZnSe & CdTe (rerun) \\
\midrule
structures / units & 23 / 59 videos & 15 / 69 videos & 20 / 151 videos \\
videos with two or more full turns / turns used & 49 / 161 & 15 / 71 & 0 / 0 \\
\midrule
turn to turn, pooled sd [95\,\% CI] & $0.07^\circ$ [0.03, 0.11] & $0.06^\circ$ [0.03, 0.08] & -- \\
video to video, $s_\mathrm{within}$ [95\,\% CI] & $0.18^\circ$ [0.10, 0.26] & $0.06^\circ$ [0.03, 0.08] & $0.17^\circ$ [0.15, 0.19] \\
range over the six combinations & 0.17--0.22 & 0.06--0.12 & 0.17 \\
structure to structure, $s_\mathrm{between}$ [95\,\% CI] & $0.51^\circ$ [0.31, 0.66] & $0.19^\circ$ [0.10, 0.25] & $0.14^\circ$ [0.09, 0.17] \\
range over the six combinations & 0.50--0.56 & 0.19--0.28 & 0.12--0.16 \\
\midrule
survival, selected combination & 96.2\% & 99.2\% & 99.1\% \\
\botrule
\end{tabular}
\end{table}

\begin{table}
\caption{Comparison with the independent reference, one block per material system, each against its own independent reference. $i$: intercept of the network against the stored reference. $d$: independent reference minus stored reference. $e = i + d$: network against the independent reference. Standard deviations over the units about their circular mean, i.e. with one common constant removed. $R = \mathrm{sd}(e)/\mathrm{sd}(d)$, with the 95\% interval of a paired percentile bootstrap over the units (20,000 resamples). Six-combination mean: mean over the six combinations of input variant and backbone. $s_\mathrm{ref}$: uncertainty of the independent reference.}
\label{tab:si_swap}
\footnotesize
\setlength{\tabcolsep}{4pt}
\begin{tabular}{>{\raggedright\arraybackslash}p{5.6cm}lll>{\raggedright\arraybackslash}p{2.6cm}}
\toprule
Case & sd($i$) & sd($d$) & sd($e$) & $R$ [95\,\% CI] \\
\midrule
\multicolumn{5}{>{\raggedright\arraybackslash}p{12cm}}{\textit{(Bi,Sb)$_2$Te$_3$: blind four-reading mean, same operator, 14 videos of 14 structures; $s_\mathrm{ref} = 0.15^\circ$}} \\
selected combination & $0.53^\circ$ & $0.61^\circ$ & $0.60^\circ$ & 0.99 [0.58, 1.81] \\
six-combination mean & $0.59^\circ$ & $0.61^\circ$ & $0.58^\circ$ & 0.95 [0.54, 1.74] \\
\midrule
\multicolumn{5}{>{\raggedright\arraybackslash}p{12cm}}{\textit{ZnSe: blind readings at equivalent positions of the principal azimuth of the stored references, same operator, 18 videos of 9 structures; $s_\mathrm{ref} = 0.23^\circ$}} \\
selected combination & $0.25^\circ$ & $0.34^\circ$ & $0.29^\circ$ & 0.85 [0.58, 1.36] \\
six-combination mean & -- & -- & -- & 0.89 [0.50, 1.54] \\
per structure (9) & -- & -- & -- & 0.69 [0.38, 2.11] \\
\midrule
\multicolumn{5}{>{\raggedright\arraybackslash}p{12cm}}{\textit{CdTe: two-passage mean of the blind second reader of our previous work \cite{Turowski_2026}, 14 videos of 5 structures; $s_\mathrm{ref} = 0.13^\circ$}} \\
selected combination & $0.24^\circ$ & $0.17^\circ$ & $0.22^\circ$ & 1.27 [0.80, 1.85] \\
six-combination mean & -- & -- & -- & 1.01 [0.59, 1.48] \\
per structure (5) & -- & -- & -- & 1.76 [0.50, 3.36] \\
\botrule
\end{tabular}
\end{table}
\FloatBarrier

\section{Input variant and backbone}\label{si:ablation}

Table~\ref{tab:ablation} gives the LOSO result of every input variant and backbone in the three material systems, with the paired differences on identical folds. The three input variants are defined in Section~2.6 of the main text, and Table~\ref{tab:si_settings_common} lists the sampling of the three frames in training. In the paired comparisons, the input variant and the backbone change the mean intercept error by at most about $0.04^\circ$. The six combinations span $0.40$--$0.45^\circ$ on (Bi,Sb)$_2$Te$_3$, $0.14$--$0.21^\circ$ on ZnSe and $0.16$--$0.20^\circ$ on the CdTe rerun.

We selected the temporal variant because it adds the direction output and has the lowest mean intercept error of the three input variants on ZnSe. There it differs from the raw variant by $-0.02^\circ$ and from the frame-wise variant by $-0.03^\circ$, and both intervals exclude zero. On (Bi,Sb)$_2$Te$_3$ and the CdTe rerun its differences from both other variants are not resolved. Its mean per-structure survival is higher than that of the raw variant by 0.6 percentage points [0.1, 1.2] on ZnSe and by 0.5 points [0.1, 1.3] on the CdTe rerun.

We retained ResNet-50, which has the lower bare MAE and the higher survival on ZnSe and the CdTe rerun. The bare MAE differs by $-0.10^\circ$ [$-0.20$, $-0.02$] and $-0.37^\circ$ [$-0.91$, $-0.05$], and the mean per-structure survival by 0.5 percentage points [0.1, 0.9] and 0.9 points [0.1, 2.1]. On (Bi,Sb)$_2$Te$_3$ the two backbones are not distinguished. The two backbones were trained on different computers (Table~\ref{tab:si_compute}), so their differences also contain the difference between the computers. Our previous work measured it at approximately $0.04^\circ$ on one fold trained on both \cite{Turowski_2026}. The backbone difference of the mean intercept error on ZnSe, $-0.04^\circ$ [$-0.08$, $-0.01$], is of this size. All other paired comparisons are between trainings on the same computer.

Within one temporal network, reading the frame triplet forward instead of one frame repeated in the three channels changes the mean intercept error by $-0.01^\circ$ on ZnSe, with an interval that excludes zero. On the CdTe rerun and on (Bi,Sb)$_2$Te$_3$ the change is not resolved. It lowers the bare MAE by $0.04^\circ$ to $0.07^\circ$ in all three material systems.

\begin{table}[htbp]
\caption{Ablation per system, leave-one-structure-out. Top: every input variant and backbone, and the reverse and single-frame modes of the temporal variant (ResNet-50). Bottom: paired differences B $-$ A on identical folds, with 95\,\% bootstrap intervals over structures. B lower counts the structures where B is lower (better for the intercept error and the bare MAE, worse for the survival). Bare MAE: mean absolute error before the postprocessing, per structure over its frames, then over structures. Survival differences are means of per-structure differences in percentage points (pp). The pairs use ResNet-50 except R18 $\to$ R50, and the forward order except single $\to$ forward (one frame in all three channels). CdTe (rerun): the dataset of our previous work \cite{Turowski_2026} under this paper's procedure. A value printed as $-0.00$ or $+0.00$ is closer to zero than $0.005^\circ$ and has the sign shown. A survival difference printed as $-0.0$ or $+0.0$ is closer to zero than 0.05 percentage points and has the sign shown.}
\label{tab:ablation}
\footnotesize
\setlength{\tabcolsep}{3pt}
\begin{tabular}{@{}c@{}}\setbox0=\hbox{%
\begin{tabular}{@{}c@{}}
\begin{tabular}{llllll}
\toprule
Input & Backbone & Mode & bare MAE & mean $|$intercept$|$ [95\,\% CI] & survival \\
\midrule
\multicolumn{6}{l}{\textit{(Bi,Sb)$_2$Te$_3$, $N = 23$}} \\
raw & ResNet-18 & -- & $0.82^\circ$ & $0.42^\circ$ [0.27, 0.59] & 95.3\% \\
raw & ResNet-50 & -- & $0.77^\circ$ & $0.40^\circ$ [0.25, 0.57] & 96.3\% \\
frame-wise & ResNet-18 & -- & $0.72^\circ$ & $0.43^\circ$ [0.27, 0.62] & 96.2\% \\
frame-wise & ResNet-50 & -- & $0.74^\circ$ & $0.45^\circ$ [0.29, 0.63] & 96.6\% \\
temporal & ResNet-18 & forward & $0.70^\circ$ & $0.43^\circ$ [0.28, 0.59] & 96.4\% \\
temporal & ResNet-50 & forward & $0.72^\circ$ & $0.42^\circ$ [0.28, 0.58] & 96.2\% \\
temporal & ResNet-50 & reverse & $0.75^\circ$ & $0.41^\circ$ [0.27, 0.57] & 96.2\% \\
temporal & ResNet-50 & single & $0.77^\circ$ & $0.38^\circ$ [0.23, 0.56] & 95.7\% \\
\midrule
\multicolumn{6}{l}{\textit{ZnSe, $N = 15$}} \\
raw & ResNet-18 & -- & $0.85^\circ$ & $0.21^\circ$ [0.13, 0.31] & 97.9\% \\
raw & ResNet-50 & -- & $0.68^\circ$ & $0.16^\circ$ [0.09, 0.24] & 98.6\% \\
frame-wise & ResNet-18 & -- & $0.70^\circ$ & $0.19^\circ$ [0.11, 0.28] & 98.4\% \\
frame-wise & ResNet-50 & -- & $0.59^\circ$ & $0.17^\circ$ [0.09, 0.26] & 99.0\% \\
temporal & ResNet-18 & forward & $0.66^\circ$ & $0.18^\circ$ [0.10, 0.27] & 98.7\% \\
temporal & ResNet-50 & forward & $0.56^\circ$ & $0.14^\circ$ [0.07, 0.22] & 99.2\% \\
temporal & ResNet-50 & reverse & $0.57^\circ$ & $0.15^\circ$ [0.08, 0.23] & 99.3\% \\
temporal & ResNet-50 & single & $0.63^\circ$ & $0.15^\circ$ [0.08, 0.23] & 99.1\% \\
\midrule
\multicolumn{6}{l}{\textit{CdTe (rerun), $N = 20$}} \\
raw & ResNet-18 & -- & $1.09^\circ$ & $0.16^\circ$ [0.13, 0.19] & 98.3\% \\
raw & ResNet-50 & -- & $0.83^\circ$ & $0.18^\circ$ [0.15, 0.21] & 98.6\% \\
frame-wise & ResNet-18 & -- & $1.25^\circ$ & $0.20^\circ$ [0.16, 0.25] & 98.1\% \\
frame-wise & ResNet-50 & -- & $0.72^\circ$ & $0.18^\circ$ [0.15, 0.21] & 99.1\% \\
temporal & ResNet-18 & forward & $1.11^\circ$ & $0.18^\circ$ [0.15, 0.21] & 98.3\% \\
temporal & ResNet-50 & forward & $0.74^\circ$ & $0.17^\circ$ [0.15, 0.20] & 99.1\% \\
temporal & ResNet-50 & reverse & $0.77^\circ$ & $0.18^\circ$ [0.15, 0.21] & 99.1\% \\
temporal & ResNet-50 & single & $0.80^\circ$ & $0.19^\circ$ [0.16, 0.22] & 99.0\% \\
\botrule
\end{tabular}
\\[6pt]
\begin{tabular}{lllllll}
\toprule
& \multicolumn{2}{c}{mean $|$intercept$|$ ($^\circ$)} & \multicolumn{2}{c}{survival (pp)} & \multicolumn{2}{c}{bare MAE ($^\circ$)} \\
\cmidrule(lr){2-3}\cmidrule(lr){4-5}\cmidrule(lr){6-7}
Pair A $\to$ B & $\Delta$ [95\,\% CI] & B lower & $\Delta$ [95\,\% CI] & B lower & $\Delta$ [95\,\% CI] & B lower \\
\midrule
\multicolumn{7}{l}{\textit{(Bi,Sb)$_2$Te$_3$, $N = 23$}} \\
raw $\to$ temporal & $+0.03$ $[-0.03, +0.08]$ & 11 of 23 & $+0.5$ $[-0.3, +1.6]$ & 12 of 23 & $-0.05$ $[-0.19, +0.05]$ & 14 of 23 \\
frame-wise $\to$ temporal & $-0.03$ $[-0.09, +0.04]$ & 15 of 23 & $-0.1$ $[-0.9, +0.7]$ & 12 of 23 & $-0.02$ $[-0.08, +0.04]$ & 11 of 23 \\
R18 $\to$ R50 & $-0.01$ $[-0.06, +0.06]$ & 15 of 23 & $-0.0$ $[-0.9, +0.8]$ & 11 of 23 & $+0.02$ $[-0.03, +0.07]$ & 11 of 23 \\
single $\to$ forward & $+0.04$ $[-0.02, +0.12]$ & 9 of 23 & $+0.7$ $[-0.2, +2.1]$ & 8 of 23 & $-0.04$ $[-0.08, -0.00]$ & 19 of 23 \\
\midrule
\multicolumn{7}{l}{\textit{ZnSe, $N = 15$}} \\
raw $\to$ temporal & $-0.02$ $[-0.05, -0.00]$ & 12 of 15 & $+0.6$ $[+0.1, +1.2]$ & 2 of 15 & $-0.13$ $[-0.30, +0.00]$ & 8 of 15 \\
frame-wise $\to$ temporal & $-0.03$ $[-0.06, -0.01]$ & 11 of 15 & $+0.2$ $[-0.1, +0.5]$ & 4 of 15 & $-0.03$ $[-0.12, +0.05]$ & 9 of 15 \\
R18 $\to$ R50 & $-0.04$ $[-0.08, -0.01]$ & 12 of 15 & $+0.5$ $[+0.1, +0.9]$ & 4 of 15 & $-0.10$ $[-0.20, -0.02]$ & 11 of 15 \\
single $\to$ forward & $-0.01$ $[-0.02, -0.00]$ & 11 of 15 & $+0.1$ $[-0.1, +0.3]$ & 6 of 15 & $-0.07$ $[-0.13, -0.02]$ & 12 of 15 \\
\midrule
\multicolumn{7}{l}{\textit{CdTe (rerun), $N = 20$}} \\
raw $\to$ temporal & $-0.01$ $[-0.03, +0.01]$ & 12 of 20 & $+0.5$ $[+0.1, +1.3]$ & 5 of 20 & $-0.09$ $[-0.30, +0.06]$ & 7 of 20 \\
frame-wise $\to$ temporal & $-0.01$ $[-0.03, +0.02]$ & 9 of 20 & $+0.1$ $[-0.5, +0.9]$ & 11 of 20 & $+0.03$ $[-0.25, +0.23]$ & 2 of 20 \\
R18 $\to$ R50 & $-0.01$ $[-0.03, +0.02]$ & 9 of 20 & $+0.9$ $[+0.1, +2.1]$ & 3 of 20 & $-0.37$ $[-0.91, -0.05]$ & 17 of 20 \\
single $\to$ forward & $-0.02$ $[-0.03, +0.00]$ & 13 of 20 & $+0.2$ $[+0.0, +0.4]$ & 5 of 20 & $-0.06$ $[-0.10, -0.03]$ & 15 of 20 \\
\botrule
\end{tabular}
\end{tabular}}%
\ifdim\wd0>\textwidth\resizebox{\textwidth}{!}{\box0}\else\box0\fi\end{tabular}
\end{table}
\FloatBarrier

\section{Manipulation tests at inference}\label{si:manipulations}

The manipulation tests of our previous work \cite{Turowski_2026} are masks, blurs along one image axis and occlusion patches. Table~\ref{tab:si_manipulations} lists the masks and blurs. They were applied at inference after the frame-wise standardization and before the stacking into triplets, and occlusion patches blanked all three channels. Each ran as a full LOSO evaluation with the LOSO networks of the selected combination. Each was paired per structure with an unmanipulated evaluation on the same machine, because central processing unit (CPU) and GPU arithmetic differ slightly.

The central part of the pattern carries the information in both new material systems (Table~\ref{tab:si_manipulations}). Blanking the central $60\times60\%$ raises the mean intercept error by $4.85^\circ$ [2.95, 7.32] on (Bi,Sb)$_2$Te$_3$, with 23.5\% of frames retained, and by $0.69^\circ$ [0.47, 0.91] on ZnSe, with 23.2\%. Blanking any single border band of 20\% changes the error by at most $0.03^\circ$ on (Bi,Sb)$_2$Te$_3$ (93.6--95.5\% retained) and $0.15^\circ$ on ZnSe (98.3--98.6\%). In the occlusion test, a patch of $8\times8$ pixels over the central part shifts the estimate of a frame by $0.23^\circ$ on average in both systems. Over the outer 20\% on each side, it shifts the estimate by $0.11^\circ$ on (Bi,Sb)$_2$Te$_3$ and $0.09^\circ$ on ZnSe. The central part is thus 2.1 and 2.3 times as sensitive, and more sensitive in every structure. On (Bi,Sb)$_2$Te$_3$ a horizontal blur degrades the estimate faster than a vertical blur. At $\sigma = 4$ pixels the error rises by $0.63^\circ$ (52.2\% retained) with the horizontal blur and changes by less than $0.01^\circ$ (94.1\%) with the vertical one.

\begin{table}[htbp]
\caption{Manipulation tests at inference, without retraining: the frames of every structure through its own LOSO network of the selected combination and the unchanged postprocessing. Masks blank the region to the frame mean after the frame-wise standardization. A blur acts along one image axis only. Masking all borders preserves the center, masking the center preserves the periphery, a vertical blur preserves the positions of the features and a horizontal blur their shapes. $\Delta$: manipulation minus none per structure, mean over structures with a 95\,\% bootstrap interval over structures. Worse: structures with a larger per-structure error. A value printed as $-0.00$ or $+0.00$ is closer to zero than $0.005^\circ$ and has the sign shown.}
\label{tab:si_manipulations}
\footnotesize
\setlength{\tabcolsep}{3pt}
\begin{tabular}{@{}c@{}}\setbox0=\hbox{%
\begin{tabular}{>{\raggedright\arraybackslash}p{4.4cm}llll}
\toprule
Manipulation & \shortstack[l]{\strut mean $|$intercept$|$\\{}\strut [95\,\% CI]} & survival & \shortstack[l]{\strut $\Delta$ mean $|$intercept$|$\\{}\strut [95\,\% CI]} & worse \\
\midrule
\multicolumn{5}{l}{\textit{(Bi,Sb)$_2$Te$_3$, $N = 23$}} \\
none & $0.42^\circ$ [0.28, 0.58] & 96.2\% & -- & -- \\
top 20\,\% masked & $0.41^\circ$ [0.27, 0.56] & 95.5\% & $-0.02^\circ$ $[-0.09, +0.04]$ & 13 of 23 \\
bottom 20\,\% masked & $0.42^\circ$ [0.29, 0.57] & 95.2\% & $-0.00^\circ$ $[-0.04, +0.03]$ & 13 of 23 \\
left 20\,\% masked & $0.45^\circ$ [0.31, 0.59] & 93.6\% & $+0.03^\circ$ $[-0.06, +0.11]$ & 14 of 23 \\
right 20\,\% masked & $0.42^\circ$ [0.28, 0.57] & 94.7\% & $-0.01^\circ$ $[-0.06, +0.04]$ & 13 of 23 \\
top-left 30\,\% $\times$ 30\,\% masked (holder corner) & $0.38^\circ$ [0.24, 0.54] & 95.7\% & $-0.04^\circ$ $[-0.09, -0.00]$ & 8 of 23 \\
all borders 20\,\% masked (center 60\,\% kept) & $0.53^\circ$ [0.35, 0.72] & 82.6\% & $+0.10^\circ$ $[-0.05, +0.26]$ & 14 of 23 \\
center 60\,\% $\times$ 60\,\% masked & $5.27^\circ$ [3.36, 7.79] & 23.5\% & $+4.85^\circ$ $[+2.95, +7.32]$ & 22 of 23 \\
vertical blur, $\sigma = 2$ px & $0.41^\circ$ [0.26, 0.59] & 95.4\% & $-0.02^\circ$ $[-0.11, +0.08]$ & 13 of 23 \\
vertical blur, $\sigma = 4$ px & $0.43^\circ$ [0.29, 0.59] & 94.1\% & $+0.00^\circ$ $[-0.10, +0.11]$ & 13 of 23 \\
vertical blur, $\sigma = 8$ px & $0.42^\circ$ [0.29, 0.57] & 86.0\% & $-0.01^\circ$ $[-0.16, +0.17]$ & 12 of 23 \\
vertical blur, $\sigma = 16$ px & $1.16^\circ$ [0.84, 1.52] & 58.8\% & $+0.74^\circ$ $[+0.38, +1.12]$ & 18 of 23 \\
horizontal blur, $\sigma = 2$ px & $0.58^\circ$ [0.39, 0.81] & 81.8\% & $+0.16^\circ$ $[+0.00, +0.33]$ & 14 of 23 \\
horizontal blur, $\sigma = 4$ px & $1.06^\circ$ [0.74, 1.43] & 52.2\% & $+0.63^\circ$ $[+0.34, +1.00]$ & 19 of 23 \\
horizontal blur, $\sigma = 8$ px & $4.72^\circ$ [2.83, 7.05] & 21.7\% & $+4.29^\circ$ $[+2.42, +6.60]$ & 21 of 23 \\
\midrule
\multicolumn{5}{l}{\textit{ZnSe, $N = 15$}} \\
none & $0.14^\circ$ [0.07, 0.22] & 99.2\% & -- & -- \\
top 20\,\% masked & $0.15^\circ$ [0.08, 0.25] & 98.3\% & $+0.01^\circ$ $[-0.01, +0.04]$ & 10 of 15 \\
bottom 20\,\% masked & $0.14^\circ$ [0.07, 0.22] & 98.6\% & $+0.00^\circ$ $[-0.00, +0.01]$ & 8 of 15 \\
left 20\,\% masked & $0.29^\circ$ [0.21, 0.38] & 98.3\% & $+0.15^\circ$ $[+0.02, +0.26]$ & 11 of 15 \\
right 20\,\% masked & $0.28^\circ$ [0.20, 0.38] & 98.6\% & $+0.15^\circ$ $[+0.08, +0.20]$ & 13 of 15 \\
top-left 30\,\% $\times$ 30\,\% masked (holder corner) & $0.20^\circ$ [0.14, 0.26] & 98.8\% & $+0.06^\circ$ $[-0.00, +0.11]$ & 9 of 15 \\
all borders 20\,\% masked (center 60\,\% kept) & $0.19^\circ$ [0.11, 0.28] & 89.5\% & $+0.05^\circ$ $[+0.01, +0.10]$ & 11 of 15 \\
center 60\,\% $\times$ 60\,\% masked & $0.83^\circ$ [0.62, 1.04] & 23.2\% & $+0.69^\circ$ $[+0.47, +0.91]$ & 14 of 15 \\
vertical blur, $\sigma = 2$ px & $0.20^\circ$ [0.11, 0.30] & 97.3\% & $+0.06^\circ$ $[+0.01, +0.10]$ & 12 of 15 \\
vertical blur, $\sigma = 4$ px & $0.33^\circ$ [0.22, 0.45] & 86.7\% & $+0.19^\circ$ $[+0.11, +0.28]$ & 13 of 15 \\
vertical blur, $\sigma = 8$ px & $0.67^\circ$ [0.53, 0.82] & 46.8\% & $+0.53^\circ$ $[+0.40, +0.65]$ & 14 of 15 \\
vertical blur, $\sigma = 16$ px & $6.88^\circ$ [2.58, 12.10] & 16.6\% & $+6.74^\circ$ $[+2.45, +11.94]$ & 14 of 15 \\
horizontal blur, $\sigma = 2$ px & $0.21^\circ$ [0.13, 0.30] & 86.1\% & $+0.07^\circ$ $[+0.04, +0.10]$ & 13 of 15 \\
horizontal blur, $\sigma = 4$ px & $0.32^\circ$ [0.23, 0.41] & 50.0\% & $+0.18^\circ$ $[+0.11, +0.26]$ & 14 of 15 \\
horizontal blur, $\sigma = 8$ px & $1.34^\circ$ [0.71, 2.40] & 17.9\% & $+1.20^\circ$ $[+0.57, +2.25]$ & 15 of 15 \\
\botrule
\end{tabular}}%
\ifdim\wd0>\textwidth\resizebox{\textwidth}{!}{\box0}\else\box0\fi\end{tabular}
\end{table}
\FloatBarrier

\section{Evaluation across material systems without retraining}\label{si:cross}

Every LOSO network of the selected combination of (Bi,Sb)$_2$Te$_3$ was applied to every ZnSe video, and every ZnSe network to every (Bi,Sb)$_2$Te$_3$ video, without retraining (Table~\ref{tab:si_cross_material}). The frames of the other chamber were rotated by $180^\circ$ into the orientation in which the networks were trained. Predictions and labels were folded to $60^\circ$, the period of (Bi,Sb)$_2$Te$_3$ and half the period of ZnSe, and scored with the thresholds $4^\circ$ and $2^\circ$. Predictions carrying no information about the azimuth would retain 6.7\% of the frames, the width of the second trimming window divided by this period. A network counts the azimuth from the reference direction of its own material system. Every intercept on the other system is therefore shifted by one constant, the angle between the two reference directions. This constant was estimated for each LOSO network from the labels of the other system, as the circular mean of its per-structure mean intercepts, and subtracted.

Neither set of networks gives a usable estimate on the frames of the other material system. Pooled over all LOSO networks and videos, the (Bi,Sb)$_2$Te$_3$ networks retain 25.5\% of the ZnSe frames and the ZnSe networks 33.6\% of the (Bi,Sb)$_2$Te$_3$ frames. Scored in the same way, they retain 96.2\% and 98.5\% of the frames of their own systems. The mean intercept error after subtraction of the constant is $0.83^\circ$ on ZnSe frames and $1.96^\circ$ on (Bi,Sb)$_2$Te$_3$ frames, as a median over the LOSO networks. Both values tend to understate the error, because the constant was estimated from the same intercepts from which it was subtracted. We read the estimate as unusable, because the pooled survival is 33.6\% at best.

\begin{table}[htbp]
\caption{Evaluation across material systems without retraining: the LOSO networks of the selected combination of one system applied to the frames of the other, beside each system's own holdout result. Error without retraining: median over the LOSO networks of the mean over structures of the per-structure mean $|$intercept $- c_f|$, with $c_f$ the constant of LOSO network $f$ between the two systems' azimuths. Own holdout: mean over structures of the per-structure error, no constant removed. Pooled centered: intercepts averaged over the LOSO networks, centered on the pooled constant $c$. Survival: pooled over all videos and LOSO networks. Resultant: 1 when the predictions follow the labels, 0 when they carry no information about the azimuth. The frames of the other material system were rotated by $180^\circ$ into the networks' training orientation at evaluation time. Every row is scored at the common $60^\circ$ period.}
\label{tab:si_cross_material}
\footnotesize
\setlength{\tabcolsep}{3pt}
\begin{tabular}{@{}c@{}}\setbox0=\hbox{%
\begin{tabular}{llllllll}
\toprule
Models $\to$ frames & \shortstack[l]{\strut error without\\{}\strut retraining} & \shortstack[l]{\strut own holdout\\{}\strut mean\\{}\strut $|$intercept$|$} & \shortstack[l]{\strut pooled centered\\{}\strut [95\,\% CI]} & survival & \shortstack[l]{\strut constant\\{}\strut $c$} & resultant & \shortstack[l]{\strut within\\{}\strut $1^\circ$ of $c$} \\
\midrule
\multicolumn{8}{l}{\textit{without retraining}} \\
(Bi,Sb)$_2$Te$_3$ $\to$ ZnSe & $0.83^\circ$ & -- & $0.44^\circ$ [0.28, 0.60] & 25.5\% & $+0.80^\circ$ & 0.53 & 13 of 15 \\
ZnSe $\to$ (Bi,Sb)$_2$Te$_3$ & $1.96^\circ$ & -- & $1.30^\circ$ [0.81, 1.74] & 33.6\% & $-0.40^\circ$ & 0.66 & 11 of 23 \\
\midrule
\multicolumn{8}{l}{\textit{own holdout}} \\
(Bi,Sb)$_2$Te$_3$ & -- & $0.42^\circ$ & $0.42^\circ$ [0.28, 0.58] & 96.2\% & $0.00^\circ$ & 0.99 & 20 of 23 \\
ZnSe & -- & $0.14^\circ$ & $0.15^\circ$ [0.07, 0.22] & 98.5\% & $+0.07^\circ$ & 1.00 & 15 of 15 \\
\midrule
\multicolumn{8}{l}{\textit{chance level, thresholds 4, 2}} \\
chance level & -- & -- & -- & 6.7\% & -- & 0.00 & -- \\
\botrule
\end{tabular}}%
\ifdim\wd0>\textwidth\resizebox{\textwidth}{!}{\box0}\else\box0\fi\end{tabular}
\end{table}
\FloatBarrier

\section{Start weights from another material system}\label{si:startweights}

The start-weight series tests whether the weights trained on another material system, a RHEED-trained start, are a better start than ImageNet weights. Three source models per material system were trained in the selected combination on all structures, with disjoint validation pairs and no holdout structure. The network of the material system under test, the target, loaded the backbone of a source model with a fresh output head, because the source head encodes the source period. Where the recordings differ in orientation, the target frames were rotated by $180^\circ$ into the orientation of the source model, in training and evaluation. The ImageNet start used the frames as recorded. The targets were trained on the partitions at $p = 7$ and 10 of Table~\ref{tab:si_ladder}, partition $k$ starting from source model $(k-1) \bmod 3$. Each start is paired with the ImageNet start of the same partition, with the same head initialization, data order and augmentation. Differences are formed per video, averaged per structure and resampled over structures.

No start from another material system changes the mean intercept error by more than $0.05^\circ$ (Table~\ref{tab:si_s1}). Five of the twelve intervals exclude zero, all five in favor of the RHEED-trained start, by $0.03$--$0.05^\circ$. None of the five is on the (Bi,Sb)$_2$Te$_3$ target. The pooled survival is never lower than with the ImageNet start and up to 3.1 percentage points higher. The bare MAE is lower in eleven of the twelve starts, with eight intervals excluding zero. The two RHEED-trained starts of each target were also compared on identical partitions. No difference between a start from the same chamber and one from the other chamber is resolved, on (Bi,Sb)$_2$Te$_3$ or on the CdTe rerun.

\begin{table}[htbp]
\caption{Start-weight series (selected combination). Each target material system was trained at $p = 7$ and 10 on the same ten partitions per $p$, from the ImageNet weights and from the backbone of a source model of another material system. $^\dagger$: source from the other chamber, with the target frames rotated by $180^\circ$ into the orientation of the source model. The unmarked RHEED-trained starts are from the same chamber. $d$: paired difference of the intercept error, start minus ImageNet per structure, then the mean over structures. A negative $d$ favors the start. Better: structures and partitions with $d < 0$. $\Delta$ survival: pooled, start minus ImageNet, in percentage points. $\Delta$ bare MAE: the same paired difference for the bare MAE. Intervals: 95\% bootstrap over structures. A value printed as $-0.00$ or $+0.00$ is closer to zero than $0.005^\circ$ and has the sign shown.}
\label{tab:si_s1}
\footnotesize
\setlength{\tabcolsep}{4pt}
\begin{tabular}{@{}rlllll@{}}
\toprule
$p$ & Start & $d$ & better: structures, & $\Delta$ survival & $\Delta$ bare MAE \\
 & & ($^\circ$) [95\,\% CI] & partitions & (pp) & ($^\circ$) [95\,\% CI] \\
\midrule
\multicolumn{6}{@{}l}{\textit{(Bi,Sb)$_2$Te$_3$ target, $N = 23$}} \\
7 & ZnSe$^\dagger$ & $-0.01$ [$-0.04$, $+0.02$] & 12 of 23, 4 of 10 & $+1.6$ & $-0.04$ [$-0.08$, $-0.01$] \\
7 & CdTe & $+0.00$ [$-0.02$, $+0.03$] & 9 of 23, 5 of 10 & $+1.7$ & $-0.05$ [$-0.11$, $+0.00$] \\
10 & ZnSe$^\dagger$ & $-0.01$ [$-0.05$, $+0.02$] & 10 of 23, 6 of 10 & $+1.7$ & $-0.05$ [$-0.09$, $-0.01$] \\
10 & CdTe & $-0.02$ [$-0.06$, $+0.01$] & 15 of 23, 7 of 10 & $+1.7$ & $-0.07$ [$-0.11$, $-0.03$] \\
\midrule
\multicolumn{6}{@{}l}{\textit{ZnSe target, $N = 15$}} \\
7 & (Bi,Sb)$_2$Te$_3^\dagger$ & $+0.01$ [$-0.01$, $+0.02$] & 8 of 15, 7 of 10 & $+1.0$ & $-0.10$ [$-0.25$, $+0.02$] \\
7 & CdTe$^\dagger$ & $-0.03$ [$-0.05$, $-0.01$] & 12 of 15, 9 of 10 & $+1.5$ & $-0.31$ [$-0.42$, $-0.22$] \\
10 & (Bi,Sb)$_2$Te$_3^\dagger$ & $-0.00$ [$-0.02$, $+0.01$] & 8 of 15, 4 of 10 & $+0.0$ & $+0.04$ [$-0.05$, $+0.12$] \\
10 & CdTe$^\dagger$ & $-0.00$ [$-0.02$, $+0.01$] & 9 of 15, 4 of 10 & $+0.3$ & $-0.10$ [$-0.25$, $+0.02$] \\
\midrule
\multicolumn{6}{@{}l}{\textit{CdTe (rerun) target, $N = 20$}} \\
7 & (Bi,Sb)$_2$Te$_3$ & $-0.05$ [$-0.07$, $-0.02$] & 16 of 20, 9 of 10 & $+2.7$ & $-0.81$ [$-1.35$, $-0.38$] \\
7 & ZnSe$^\dagger$ & $-0.04$ [$-0.06$, $-0.02$] & 15 of 20, 9 of 10 & $+3.1$ & $-0.91$ [$-1.34$, $-0.55$] \\
10 & (Bi,Sb)$_2$Te$_3$ & $-0.03$ [$-0.06$, $-0.01$] & 14 of 20, 10 of 10 & $+1.4$ & $-0.42$ [$-0.82$, $-0.14$] \\
10 & ZnSe$^\dagger$ & $-0.03$ [$-0.05$, $-0.01$] & 16 of 20, 10 of 10 & $+2.2$ & $-0.63$ [$-1.06$, $-0.30$] \\
\botrule
\end{tabular}
\end{table}
\FloatBarrier

\section{Label-free training}\label{si:labelfree}

The three steps of label-free training and the calibration that follows them are described in Section~2.4 of the main text. This section gives the settings that the main text leaves out, and Tables~\ref{tab:si_lf_loso} to~\ref{tab:si_lf_start_comparison} give the results.

\textit{Single-video networks.} Each was trained from ImageNet weights for 150 epochs with a batch of 256 frames, and otherwise as in supervised training. There was no validation set, and the weights of the last epoch were kept. Each read the other videos of the training and validation structures as forward triplets at a stride of one frame, in single precision and without augmentation. Section~\ref{si:settings} gives the training times.

\textit{Discarded readings.} A reading was discarded if the postprocessing retained fewer than 10 frames after a trimming pass, or less than 2.5 times the chance survival. The chance survival is the fraction of frames that predictions carrying no information about the azimuth would retain. It equals the width of the second trimming window divided by the period, 6.7\% for (Bi,Sb)$_2$Te$_3$ and 5.6\% for ZnSe and the CdTe rerun. A single-video network was discarded if its intercept on its own video differed from zero by more than $2^\circ$.

\textit{Synchronization.} In the eigenvector form of angular synchronization \cite{Singer_2011}, the pairwise offsets are written as complex numbers of unit modulus and collected in a Hermitian matrix. The phases of its leading eigenvector give the offsets. Each reading was weighted by the inverse of the product of the numbers of videos of the two structures involved, so that a structure with many videos does not dominate. Only the readings by the networks of the training videos entered. One round of votes then refined the result, with the circular median taken within each structure first and then over structures, so that every structure has one vote. The weights and the round of votes are additions to the method of ref.~\citenum{Singer_2011}.

\textit{Training of the offsets and selection of the checkpoint.} From the second epoch on, the offsets of the training videos were updated at every step by an Adam optimizer. Its peak step of $0.5^\circ$ followed the learning-rate schedule of the network. For a validation video, the predictions should follow its rotation angle $\omega t_k$ along a line of slope 1, shifted by an unknown constant. At the end of every epoch this constant was estimated for each validation video from the predictions themselves, as the intercept of the postprocessing. The validation MAE of label-free training is the mean absolute deviation of the predictions from $\omega t_k$ plus this constant, wrapped at the period, over all validation frames. A constant shift of a whole video does not enter it. The checkpoint with the lowest value was kept.

\textit{Results.} Table~\ref{tab:si_lf_loso} gives the error of every holdout structure under LOSO evaluation, with one and with three labeled videos, beside that after supervised training on the same fold. Table~\ref{tab:si_lf_ladder} gives the same comparison along the partition series. Table~\ref{tab:si_lf_start_comparison} sets the trainings of the main text beside trainings from random starting offsets on the same partitions and folds. It counts the partitions and folds in which a holdout structure ended more than $5^\circ$ from its reference for a typical labeled video.

\begin{table}[htbp]
\caption{One and three labeled videos under leave-one-structure-out evaluation (the LOSO folds of the selected combination), per holdout structure. Label-free training: the offsets are initialized from single-video networks by angular synchronization and held fixed in the first epoch. One labeled video: its offset is subtracted from the intercepts of the holdout structure. The error given is the median over every video of the training and validation structures as the labeled one, i.e. for a typical labeled video. Three labeled videos: the first recorded video of each of three training or validation structures is labeled, and the circular median of the three offsets is subtracted. The error given is the median over all three-structure choices. Supervised training: its error on the same fold. Differences: one or three labeled videos minus supervised training, per structure. Differences are computed before rounding. Survival: frames retained in the holdout structure, label-free / supervised. Mean rows: mean over structures. 95\,\% CI: the 95\,\% bootstrap interval over structures (10,000 resamples). A value printed as $-0.00$ or $+0.00$ is closer to zero than $0.005^\circ$ and has the sign shown. $^\dagger$Survival pooled over the frames of the system.}
\label{tab:si_lf_loso}
\footnotesize
\setlength{\tabcolsep}{3pt}
\begin{tabular}{@{}lllllll@{}}
\toprule
Structure & \shortstack[l]{\strut one labeled\\{}\strut video ($^\circ$)} & \shortstack[l]{\strut three labeled\\{}\strut videos ($^\circ$)} & \shortstack[l]{\strut supervised\\{}\strut training ($^\circ$)} & \shortstack[l]{\strut difference,\\{}\strut one minus\\{}\strut supervised ($^\circ$)} & \shortstack[l]{\strut difference,\\{}\strut three minus\\{}\strut supervised ($^\circ$)} & \shortstack[l]{\strut survival,\\{}\strut label-free /\\{}\strut supervised (\%)} \\
\midrule
\multicolumn{7}{@{}l}{\textit{(Bi,Sb)$_2$Te$_3$, $N = 23$}} \\
V031326A & 0.38 & 0.39 & 1.24 & $-0.86$ & $-0.86$ & 74.6 / 69.1 \\
V031326B & 0.45 & 0.45 & 0.84 & $-0.40$ & $-0.40$ & 81.0 / 78.1 \\
V033026A & 1.29 & 1.30 & 1.15 & $+0.14$ & $+0.14$ & 100.0 / 99.8 \\
V033126A & 0.44 & 0.37 & 0.61 & $-0.17$ & $-0.24$ & 99.7 / 99.4 \\
V042226A & 0.18 & 0.17 & 0.16 & $+0.02$ & $+0.01$ & 100.0 / 100.0 \\
V042226B & 0.18 & 0.15 & 0.76 & $-0.58$ & $-0.61$ & 100.0 / 100.0 \\
V070626A & 0.77 & 0.78 & 1.03 & $-0.26$ & $-0.25$ & 99.7 / 99.7 \\
V070726A & 0.16 & 0.09 & 0.05 & $+0.11$ & $+0.04$ & 99.9 / 100.0 \\
V070726B & 0.12 & 0.08 & 0.09 & $+0.03$ & $-0.01$ & 99.9 / 99.9 \\
V070926A & 0.16 & 0.13 & 0.07 & $+0.08$ & $+0.06$ & 96.2 / 92.1 \\
V070926B & 0.20 & 0.13 & 0.55 & $-0.36$ & $-0.42$ & 85.6 / 88.3 \\
V071626A & 0.79 & 0.78 & 0.70 & $+0.09$ & $+0.08$ & 99.9 / 99.8 \\
V071626B & 0.19 & 0.19 & 0.22 & $-0.03$ & $-0.03$ & 99.7 / 99.1 \\
V071626C & 0.16 & 0.13 & 0.29 & $-0.12$ & $-0.16$ & 100.0 / 99.9 \\
V072226A & 0.26 & 0.22 & 0.21 & $+0.05$ & $+0.01$ & 100.0 / 100.0 \\
V072226B & 0.20 & 0.17 & 0.34 & $-0.13$ & $-0.17$ & 100.0 / 99.4 \\
V072226C & 0.15 & 0.08 & 0.15 & $-0.01$ & $-0.07$ & 100.0 / 100.0 \\
V081926A & 0.20 & 0.15 & 0.19 & $+0.01$ & $-0.04$ & 100.0 / 100.0 \\
V081926B & 0.26 & 0.26 & 0.25 & $+0.01$ & $+0.01$ & 100.0 / 99.9 \\
V081926C & 0.26 & 0.24 & 0.40 & $-0.13$ & $-0.15$ & 96.5 / 96.1 \\
V082526A & 0.15 & 0.11 & 0.22 & $-0.07$ & $-0.11$ & 99.8 / 98.8 \\
V082526B & 0.24 & 0.23 & 0.17 & $+0.07$ & $+0.05$ & 93.7 / 90.3 \\
V082526C & 0.15 & 0.09 & 0.06 & $+0.09$ & $+0.03$ & 99.9 / 99.9 \\
mean & 0.32 & 0.29 & 0.42 & $-0.10$ & $-0.13$ & 97.0 / 96.2$^\dagger$ \\
95\,\% CI & [0.22, 0.44] & [0.19, 0.42] & [0.28, 0.58] & [$-0.21$, $-0.02$] & [$-0.24$, $-0.05$] &  \\
\botrule
\end{tabular}
\end{table}
\begin{table}[htbp]
\addtocounter{table}{-1}
\def\theHtable{\thetable.cont}
\caption{(continued) ZnSe and the CdTe rerun.}
\label{tab:si_lf_loso_cont}
\footnotesize
\setlength{\tabcolsep}{3pt}
\begin{tabular}{@{}lllllll@{}}
\toprule
Structure & \shortstack[l]{\strut one labeled\\{}\strut video ($^\circ$)} & \shortstack[l]{\strut three labeled\\{}\strut videos ($^\circ$)} & \shortstack[l]{\strut supervised\\{}\strut training ($^\circ$)} & \shortstack[l]{\strut difference,\\{}\strut one minus\\{}\strut supervised ($^\circ$)} & \shortstack[l]{\strut difference,\\{}\strut three minus\\{}\strut supervised ($^\circ$)} & \shortstack[l]{\strut survival,\\{}\strut label-free /\\{}\strut supervised (\%)} \\
\midrule
\multicolumn{7}{@{}l}{\textit{ZnSe, $N = 15$}} \\
P110321A & 0.14 & 0.08 & 0.01 & $+0.13$ & $+0.07$ & 100.0 / 100.0 \\
P110421A & 0.32 & 0.29 & 0.25 & $+0.07$ & $+0.04$ & 99.5 / 99.3 \\
P110521A & 0.09 & 0.06 & 0.02 & $+0.07$ & $+0.04$ & 99.1 / 99.2 \\
P110921A & 0.12 & 0.06 & 0.05 & $+0.07$ & $+0.01$ & 100.0 / 100.0 \\
P111021A & 0.22 & 0.23 & 0.11 & $+0.12$ & $+0.12$ & 99.3 / 98.8 \\
P111721A & 0.29 & 0.28 & 0.33 & $-0.05$ & $-0.05$ & 100.0 / 100.0 \\
P111821A & 0.15 & 0.13 & 0.02 & $+0.12$ & $+0.11$ & 100.0 / 99.8 \\
P112321A & 0.10 & 0.07 & 0.07 & $+0.03$ & $+0.00$ & 100.0 / 100.0 \\
P112421A & 0.14 & 0.13 & 0.04 & $+0.10$ & $+0.09$ & 99.9 / 99.8 \\
P112421B & 0.38 & 0.41 & 0.50 & $-0.12$ & $-0.09$ & 95.5 / 95.2 \\
P112621A & 0.24 & 0.24 & 0.16 & $+0.08$ & $+0.08$ & 99.8 / 99.2 \\
P112921A & 0.10 & 0.06 & 0.02 & $+0.09$ & $+0.04$ & 100.0 / 100.0 \\
P113021A & 0.25 & 0.27 & 0.38 & $-0.14$ & $-0.11$ & 100.0 / 100.0 \\
P120221A & 0.09 & 0.06 & 0.03 & $+0.06$ & $+0.02$ & 100.0 / 100.0 \\
P120321A & 0.10 & 0.07 & 0.08 & $+0.01$ & $-0.01$ & 93.9 / 94.7 \\
mean & 0.18 & 0.16 & 0.14 & $+0.04$ & $+0.02$ & 99.2 / 99.2$^\dagger$ \\
95\,\% CI & [0.14, 0.23] & [0.11, 0.22] & [0.07, 0.22] & [$-0.00$, $+0.08$] & [$-0.01$, $+0.06$] &  \\
\midrule
\multicolumn{7}{@{}l}{\textit{CdTe (rerun), $N = 20$}} \\
V011425A & 0.15 & 0.13 & 0.10 & $+0.05$ & $+0.03$ & 100.0 / 100.0 \\
V011525A & 0.16 & 0.12 & 0.07 & $+0.09$ & $+0.05$ & 100.0 / 100.0 \\
V011625A & 0.21 & 0.23 & 0.21 & $-0.00$ & $+0.02$ & 97.9 / 97.3 \\
V012225B & 0.17 & 0.13 & 0.21 & $-0.04$ & $-0.08$ & 99.7 / 98.8 \\
V012325A & 0.16 & 0.13 & 0.10 & $+0.06$ & $+0.03$ & 99.9 / 99.9 \\
V012325B & 0.20 & 0.18 & 0.20 & $-0.01$ & $-0.03$ & 99.8 / 99.7 \\
V012925A & 0.22 & 0.22 & 0.27 & $-0.05$ & $-0.05$ & 96.7 / 96.6 \\
V100224A & 0.31 & 0.26 & 0.31 & $-0.00$ & $-0.06$ & 100.0 / 100.0 \\
V100324A & 0.24 & 0.21 & 0.17 & $+0.07$ & $+0.04$ & 100.0 / 100.0 \\
V100424A & 0.25 & 0.20 & 0.16 & $+0.09$ & $+0.03$ & 100.0 / 100.0 \\
V100924A & 0.18 & 0.16 & 0.14 & $+0.04$ & $+0.02$ & 100.0 / 100.0 \\
V101024A & 0.21 & 0.14 & 0.10 & $+0.11$ & $+0.04$ & 100.0 / 99.8 \\
V101124A & 0.26 & 0.25 & 0.23 & $+0.03$ & $+0.02$ & 99.9 / 100.0 \\
V112624A & 0.19 & 0.18 & 0.16 & $+0.03$ & $+0.03$ & 92.3 / 93.4 \\
V112724A & 0.18 & 0.14 & 0.15 & $+0.03$ & $-0.01$ & 100.0 / 100.0 \\
V112824A & 0.24 & 0.20 & 0.18 & $+0.06$ & $+0.02$ & 100.0 / 100.0 \\
V120324A & 0.16 & 0.16 & 0.18 & $-0.02$ & $-0.02$ & 100.0 / 100.0 \\
V120424A & 0.37 & 0.42 & 0.25 & $+0.13$ & $+0.18$ & 100.0 / 100.0 \\
V120524A & 0.29 & 0.31 & 0.14 & $+0.15$ & $+0.17$ & 98.2 / 98.7 \\
V121724A & 0.15 & 0.13 & 0.12 & $+0.03$ & $+0.01$ & 90.6 / 98.2 \\
mean & 0.21 & 0.19 & 0.17 & $+0.04$ & $+0.02$ & 98.8 / 99.1$^\dagger$ \\
95\,\% CI & [0.19, 0.24] & [0.17, 0.23] & [0.15, 0.20] & [$+0.02$, $+0.07$] & [$-0.00$, $+0.05$] &  \\
\botrule
\end{tabular}
\end{table}
\begin{table}[htbp]
\caption{One labeled video against the number of training structures $p$, on the partitions of the partition series (Table~\ref{tab:si_ladder}) and under leave-one-structure-out evaluation (LOSO). Label-free training: the offsets are initialized from single-video networks by angular synchronization and held fixed in the first epoch. One labeled video: the error for a typical labeled video, i.e. the median over every video of the training and validation structures as the labeled one. A structure held out in several partitions enters with its mean over them, and the value given is the mean over the $N$ holdout structures. Supervised training: its error on the same partitions and folds. Difference: one labeled video minus supervised training, paired per structure and computed before rounding. Survival: frames retained, pooled over the frames of all holdout videos of the row, label-free / supervised. Largest: the largest error of a single holdout structure for a typical labeled video in any partition or fold of the row. One training per partition or fold, with one seed. 95\,\% CI: the 95\,\% bootstrap interval over structures (10,000 resamples). A value printed as $-0.00$ or $+0.00$ is closer to zero than $0.005^\circ$ and has the sign shown.}
\label{tab:si_lf_ladder}
\footnotesize
\setlength{\tabcolsep}{3pt}
\begin{tabular}{@{}lrlllll@{}}
\toprule
$p$ & $N$ & \shortstack[l]{\strut one labeled video\\{}\strut ($^\circ$) [95\,\% CI]} & \shortstack[l]{\strut supervised training\\{}\strut ($^\circ$) [95\,\% CI]} & \shortstack[l]{\strut difference\\{}\strut ($^\circ$) [95\,\% CI]} & \shortstack[l]{\strut survival, label-free\\{}\strut / supervised (\%)} & \shortstack[l]{\strut largest\\{}\strut ($^\circ$)} \\
\midrule
\multicolumn{7}{@{}l}{\textit{(Bi,Sb)$_2$Te$_3$}} \\
7 & 23 & 0.40 [0.28, 0.55] & 0.42 [0.29, 0.58] & $-0.02$ [$-0.06$, $+0.02$] & 91.8 / 90.9 & 1.79 \\
10 & 23 & 0.37 [0.26, 0.51] & 0.48 [0.35, 0.62] & $-0.10$ [$-0.19$, $-0.03$] & 93.9 / 92.4 & 1.53 \\
12 & 23 & 0.36 [0.24, 0.51] & 0.41 [0.29, 0.55] & $-0.05$ [$-0.10$, $+0.01$] & 93.8 / 93.2 & 1.75 \\
15 & 23 & 0.35 [0.25, 0.48] & 0.43 [0.30, 0.58] & $-0.08$ [$-0.17$, $-0.00$] & 94.8 / 93.7 & 1.16 \\
17 & 22 & 0.34 [0.23, 0.47] & 0.43 [0.30, 0.59] & $-0.10$ [$-0.17$, $-0.04$] & 96.1 / 96.2 & 1.47 \\
20 & 20 & 0.37 [0.25, 0.51] & 0.41 [0.27, 0.57] & $-0.04$ [$-0.10$, $+0.02$] & 95.2 / 94.3 & 1.24 \\
22, LOSO & 23 & 0.32 [0.22, 0.44] & 0.42 [0.28, 0.58] & $-0.10$ [$-0.21$, $-0.02$] & 97.0 / 96.2 & 1.29 \\
\midrule
\multicolumn{7}{@{}l}{\textit{ZnSe}} \\
7 & 15 & 0.21 [0.16, 0.26] & 0.20 [0.14, 0.26] & $+0.01$ [$-0.01$, $+0.03$] & 96.1 / 96.1 & 0.44 \\
10 & 15 & 0.19 [0.16, 0.23] & 0.17 [0.10, 0.25] & $+0.02$ [$-0.02$, $+0.06$] & 99.1 / 99.0 & 0.42 \\
12 & 13 & 0.18 [0.13, 0.23] & 0.16 [0.09, 0.24] & $+0.02$ [$-0.02$, $+0.06$] & 99.1 / 99.3 & 0.38 \\
14, LOSO & 15 & 0.18 [0.14, 0.23] & 0.14 [0.07, 0.22] & $+0.04$ [$-0.00$, $+0.08$] & 99.2 / 99.2 & 0.38 \\
\midrule
\multicolumn{7}{@{}l}{\textit{CdTe (rerun)}} \\
7 & 20 & 0.30 [0.27, 0.33] & 0.27 [0.23, 0.30] & $+0.03$ [$+0.00$, $+0.06$] & 93.0 / 92.8 & 0.67 \\
10 & 20 & 0.24 [0.21, 0.27] & 0.23 [0.19, 0.26] & $+0.01$ [$-0.01$, $+0.04$] & 95.4 / 95.5 & 0.51 \\
12 & 20 & 0.21 [0.19, 0.24] & 0.19 [0.16, 0.22] & $+0.02$ [$+0.01$, $+0.04$] & 98.3 / 98.1 & 0.44 \\
15 & 19 & 0.22 [0.19, 0.25] & 0.18 [0.15, 0.23] & $+0.03$ [$+0.02$, $+0.05$] & 98.3 / 98.1 & 0.40 \\
17 & 17 & 0.21 [0.19, 0.25] & 0.17 [0.14, 0.20] & $+0.04$ [$+0.01$, $+0.07$] & 99.5 / 99.5 & 0.40 \\
19, LOSO & 20 & 0.21 [0.19, 0.24] & 0.17 [0.15, 0.20] & $+0.04$ [$+0.02$, $+0.07$] & 98.8 / 99.1 & 0.37 \\
\botrule
\end{tabular}
\end{table}
\begin{table}[htbp]
\caption{Partitions (ten per number of training structures $p$) and LOSO folds in which a holdout structure ended more than $5^\circ$ from its reference for a typical labeled video. (a) Starting offsets from single-video networks, held fixed during the first epoch. (b) Random starting offsets, held fixed for five epochs. (c) Random starting offsets, held fixed for one epoch, where such trainings were run. One training per partition or fold, with one seed. Columns (a) and (b) differ in the starting offsets and in the epoch from which the offsets are trained, so only column (c) isolates the starting offsets.}
\label{tab:si_lf_start_comparison}
\footnotesize
\setlength{\tabcolsep}{6pt}
\begin{tabular}{@{}lrrrr@{}}
\toprule
$p$ & \shortstack[l]{\strut partitions\\{}\strut or folds} & (a) & (b) & (c) \\
\midrule
\multicolumn{5}{@{}l}{\textit{(Bi,Sb)$_2$Te$_3$}} \\
7 & 10 & 0 & -- & -- \\
10 & 10 & 0 & -- & -- \\
12 & 10 & 0 & -- & -- \\
15 & 10 & 0 & -- & -- \\
17 & 10 & 0 & -- & -- \\
20 & 10 & 0 & -- & -- \\
22, LOSO & 23 & 0 & -- & -- \\
\midrule
\multicolumn{5}{@{}l}{\textit{ZnSe}} \\
7 & 10 & 0 & 3 & 1 \\
10 & 10 & 0 & 1 & 0 \\
12 & 10 & 0 & 0 & -- \\
14, LOSO & 15 & 0 & 0 & -- \\
\midrule
\multicolumn{5}{@{}l}{\textit{CdTe (rerun)}} \\
7 & 10 & 0 & 2 & 2 \\
10 & 10 & 0 & 2 & 1 \\
12 & 10 & 0 & 0 & -- \\
15 & 10 & 0 & 2 & 0 \\
17 & 10 & 0 & 0 & -- \\
19, LOSO & 20 & 0 & 0 & -- \\
\botrule
\end{tabular}
\end{table}
\FloatBarrier

\section{Settings and computing environment}\label{si:settings}

Tables~\ref{tab:si_settings_common} and~\ref{tab:si_compute} list the settings common to all material systems, the computers, the software and the trainings.

\begin{table}[htbp]
\caption{Settings common to all systems. The preprocessing, the exposure rule, the on-the-fly augmentation, the network, the circular head and the training recipe are those of our previous work \cite{Turowski_2026}. Bootstrap intervals are two-sided 95\% percentile intervals.}
\label{tab:si_settings_common}
\footnotesize
\setlength{\tabcolsep}{3pt}
\renewcommand{\arraystretch}{0.95}
\begin{tabular}{@{}>{\raggedright\arraybackslash}p{30mm}>{\raggedright\arraybackslash}p{132mm}@{}}
\toprule
Setting & Value \\
\midrule
input image & green channel, cropped to the region of interest, resized to $96\times56$ pixels (width $\times$ height) by bicubic interpolation \\
standardization & mean and standard deviation of all retained frames of the dataset; frame-wise and temporal variants: each frame additionally brought to zero mean and unit standard deviation, before augmentation \\
backbone and head & ResNet-50 or ResNet-18, ImageNet initialization; circular output head at the period $T$ \\
optimizer & AdamW, learning rate $10^{-3}$, weight decay $10^{-4}$ \\
schedule & five warm-up epochs, then cosine decay; 150 epochs \\
batch and precision & 2,048 frames; bfloat16 mixed precision in training, single precision in evaluation \\
training seed & 1337; one training per configuration \\
checkpoint selection & the checkpoint with the lowest validation MAE \\
temporal strides $i$, $j$ & drawn at random at every access, up to $3^\circ$ of rotation each \\
repeated frame & one frame in all three channels in a quarter of the accesses; direction target 0 \\
channel swap & first and third channels swapped in half of the accesses \\
direction output & target $+1$ or $-1$, the rotation direction from the first to the third channel, 0 for a repeated frame; squared error with weight 0.5 beside the circular loss \\
bootstrap resamples & 10,000 resamples of structures; 20,000 resamples of videos for the comparison with the independent reference (Table~\ref{tab:si_swap}) \\
seeds of the draws & partitions: 41337 combined with the name of the dataset; validation pairs of the source models: 31337; (Bi,Sb)$_2$Te$_3$ videos for the blind rereadings: 20261005; random zeros of the rotation angles (single-video networks and label-free training): 20261122; random starting offsets (Table~\ref{tab:si_lf_start_comparison}, columns (b) and (c)): the training seed; common constants of the starting offsets: 20261127 ((Bi,Sb)$_2$Te$_3$), 20261125 (ZnSe), 20261126 (CdTe rerun) \\
seeds of the bootstrap & 1337: LOSO summaries and decomposition; 20261013: partition series, start-weight series and per-turn intercepts; 20261009: comparison with the independent reference, (Bi,Sb)$_2$Te$_3$; 20261014: the same, ZnSe and CdTe \\
\botrule
\end{tabular}
\end{table}

The networks were trained with one GPU per training on the two computers of our previous work \cite{Turowski_2026}, with PyTorch 2.8.0 and CUDA 12.8 (Table~\ref{tab:si_compute}). No time is compared between the two computers. Training times were measured on training computer 1, with one NVIDIA RTX A6000 per training. One LOSO fold of a ResNet-50 took 50 to 51 min with the raw and the frame-wise variant and 51 to 52 min with the temporal variant. A LOSO evaluation of the temporal variant thus took 20.1 h for (Bi,Sb)$_2$Te$_3$, 12.8 h for ZnSe and 17.2 h for the CdTe rerun. A single-video network took a median of 3.1 to 3.5 min. The 59, 69 and 151 networks of the three material systems took 3.9 h, 4.7 h and 7.8 h in total, without their reading of the other videos.

\begin{table}[htbp]
\caption{Computers, software and trainings. Top: the two training computers and what each ran, one GPU per training. Bottom: the trainings behind the figures and tables. All further analyses reuse these networks or their predictions.}
\label{tab:si_compute}
\footnotesize
\setlength{\tabcolsep}{3pt}
\begin{tabular}{@{}>{\raggedright\arraybackslash}p{22mm}>{\raggedright\arraybackslash}p{36mm}>{\raggedright\arraybackslash}p{30mm}>{\raggedright\arraybackslash}p{42mm}@{}}
\toprule
Computer & Hardware & Software & Used for \\
\midrule
training computer 1 & AMD Ryzen Threadripper PRO 5955WX, 128 GB, two NVIDIA RTX A6000 of 48 GB & AlmaLinux 9.5, Python 3.9.21 & ResNet-50 networks of the LOSO evaluation and the partition series; the 120 start-weight trainings; the single-video networks, the label-free trainings, those from random starting offsets and the selection check; all training times (the temporal variant about 1 min per fold longer) \\
training computer 2 & Intel Core i9-9820X, 64 GB, NVIDIA GeForce RTX 4090 of 24 GB & Ubuntu 24.04, Python 3.12.3 & ResNet-18 networks; the nine source models; evaluation across systems; manipulation tests \\
both training computers & -- & PyTorch 2.8.0, torchvision 0.23.0, CUDA 12.8, cuDNN 9.10.2 & the summaries of every run, on its training computer \\
\botrule
\end{tabular}

\vspace{6pt}

\begin{tabular}{@{}>{\raggedright\arraybackslash}p{40mm}>{\raggedright\arraybackslash}p{14mm}>{\raggedright\arraybackslash}p{76mm}@{}}
\toprule
Series & Trainings & Composition \\
\midrule
LOSO evaluation & 348 & six combinations of input variant and backbone on 23, 15 and 20 structures (138 + 90 + 120) \\
partition series & 140 & ten partitions at each of six, three and five sizes (60 + 30 + 50) \\
source models & 9 & three per material system \\
start-weight series & 120 & ten partitions at two sizes, for two starts on each of three targets \\
single-video networks & 279 & one per video of the dataset, each trained once (59 + 69 + 151) \\
label-free LOSO & 58 & selected combination on 23, 15 and 20 structures \\
label-free partition series & 140 & ten partitions at each of six, three and five sizes \\
random starting offsets & 115 & held fixed for five epochs, on the partitions and folds of label-free training of ZnSe and the CdTe rerun \\
random starting offsets & 50 & held fixed for one epoch, ZnSe at $p = 7$ and 10, the CdTe rerun at $p = 7$, 10 and 15 \\
selection check & 1 & one supervised ZnSe fold retrained with the checkpoint criterion of label-free training \\
total & 1,260 & \\
\botrule
\end{tabular}
\end{table}
\FloatBarrier

\bibliographystyle{achemso}
\bibliography{bibliography}